%% file: main.tex
\documentclass[aps,prx,reprint,superscriptaddress,amsmath,amssymb,longbibliography,nofootinbib,floatfix]{revtex4-2}
\usepackage[T1]{fontenc}
\usepackage{graphicx}
\usepackage{bm}
\usepackage{xcolor}
\usepackage{booktabs}
\usepackage{algpseudocode}
\usepackage[below]{placeins}
\usepackage{hyperref}
\hypersetup{colorlinks=true,linkcolor=blue!45!black,citecolor=blue!45!black,urlcolor=blue!45!black,
  pdftitle={Learning an adaptive strategy for stabilizer measurements in quantum error-correcting codes},
  pdfauthor={Xiaotian Nie, Yuqing Wang, Tao Zhang, Linghui Chen}}
\graphicspath{{figures/}}
\definecolor{draftgray}{gray}{0.45}
\newcommand{\pending}[1]{\textcolor{draftgray}{\ensuremath{\underline{\hspace{0.7cm}}}}}

\newcommand{\hist}{\mathcal{H}}
\newcommand{\loss}{\mathcal{L}}

\newcommand{\LN}{\operatorname{LN}}
\newcommand{\concat}{\operatorname{concat}}
\newcounter{algorithm}

\begin{document}
\title{Learning an adaptive strategy for stabilizer measurements\\
in quantum error-correcting codes}
\author{Xiaotian Nie}
\thanks{These authors contributed equally to this work.}
\affiliation{Intelligent Quantum Inception Co., Ltd., Haidian, Beijing 100085, China}
\affiliation{Beijing Key Laboratory of Cold Atom Quantum Computation, Tsinghua University, Beijing 100084, China}

\author{Yuqing Wang}
\thanks{These authors contributed equally to this work.}
\affiliation{Department of Physics and State Key Laboratory of Low Dimensional Quantum Physics, Tsinghua University, Beijing 100084, China}
\affiliation{Beijing Key Laboratory of Cold Atom Quantum Computation, Tsinghua University, Beijing 100084, China}

\author{Tao Zhang}
\email[Corresponding author\enspace]{tao_zhang@mail.tsinghua.edu.cn}
\affiliation{Intelligent Quantum Inception Co., Ltd., Haidian, Beijing 100085, China}
\affiliation{Chen-Ning Yang Institute for Advanced Study, Tsinghua University, Beijing 100084, China}
\affiliation{Beijing Key Laboratory of Cold Atom Quantum Computation, Tsinghua University, Beijing 100084, China}

\author{Linghui Chen}
\email[Corresponding author\enspace]{lhchen@iflytek.com}
\affiliation{iFLYTEK Research, Hefei 230088, China}
\affiliation{Intelligent Quantum Inception Co., Ltd., Haidian, Beijing 100085, China}
\affiliation{Beijing Key Laboratory of Cold Atom Quantum Computation, Tsinghua University, Beijing 100084, China}
\begin{abstract}
Quantum error correction relies on repeated stabilizer measurements to detect errors, yet those measurement circuits are themselves noisy. Measuring too frequently adds gate and readout errors, while waiting too long allows idle errors to accumulate unobserved and leaves too little syndrome information for reliable decoding. Here we train a reinforcement-learning policy that adaptively chooses when and where to measure stabilizers based on the observed measurement history. Since adaptive schedules produce sparse, irregular records, we design STGNN-D, a spatiotemporal graph neural network with dual temporal attention that separates the background timeline from actual measurements, jointly serving both the policy and the decoder. In circuit-level simulations of rotated surface-code memories, the learned policy measures only 17\% of stabilizers while reducing the storage-averaged logical error probability by about 30\% relative to optimized periodic extraction and the best heuristic baseline. Two distinct measurement patterns emerge from reinforcement learning: sparse inspection of quiet stabilizers and dense follow-up after recent local events. These results establish adaptive measurement selection as a trainable component of quantum error correction that improves logical protection at low measurement overhead.
\end{abstract}
\maketitle

\input{sections/introduction}
\input{sections/framework}
\input{sections/results}
{\clubpenalty=10000 \input{sections/policy_structure}}
\FloatBarrier
\input{sections/discussion}

\section*{Acknowledgments}
We thank Professor Hui Zhai for his guidance and for insightful discussions.

\section*{Data Availability}
The numerical simulation data supporting the findings of this study are available from the corresponding authors upon reasonable request.

\section*{AI Use Disclosure}
We used OpenAI Codex (\mbox{GPT-6 Astra}) to help develop and test the simulation and analysis code, and Google Gemini Neon to polish the text. We reviewed the revisions and take full responsibility for the manuscript and all reported results.

\appendix
\input{sections/appendix}

\bibliography{references}
\end{document}

%% file: sections/introduction.tex
\section{Introduction}
\label{sec:introduction}

In quantum error correction, stabilizer measurements extract the syndrome information that a decoder uses to infer errors without directly reading out the encoded logical state~\cite{shor1995,steane1996,gottesman1997}. Yet acquiring this information comes at a price: the extraction circuit itself can introduce errors. Repeating these measurements more frequently gives the decoder a denser record, but also exposes the code to more noisy gate and readout operations. Conversely, measuring less often limits extraction noise, but gives idle errors more time to accumulate unchecked and can leave insufficient syndrome information for reliable decoding. Choosing a measurement frequency therefore requires balancing the information gained against the errors introduced in acquiring it.

Previous work has explored this balance by optimizing or dynamically adjusting a common extraction interval~\cite{marton2025optimal,haug2026timing}, showing that logical accuracy depends nonmonotonically on the measurement period and peaks at an intermediate interval. Beyond uniform schedules, stabilizer structure and hardware constraints have also guided shorter extraction sequences~\cite{delfosse2020short} and precomputed asynchronous schedules~\cite{nagayama2017defective,anker2025dropout}. To respond during execution, heuristic feedback policies use local syndrome observations to select or revisit stabilizers~\cite{shah2025selective,takagi2020adaptive}, or to determine when repeated measurements can stop~\cite{tansuwannont2023adaptive}. Related schemes obtain additional guidance from inner-code detection or analog information~\cite{berthusen2025adaptive,sohn2026skip}. Across these approaches, however, measurement choices remain governed by prescribed schedules or hand-designed feedback rules, often tailored to specific codes or noise models. A fixed schedule cannot adapt to the evolving syndrome record, and a hand-designed rule can hardly anticipate rare or unseen event patterns.

Reinforcement learning (RL) offers a way to learn such feedback rules directly from their effect on logical performance. In quantum error correction, it has already been applied to quantum feedback~\cite{fosel2018,nie2026feedback}, code design~\cite{nautrup2019}, and decoding with adaptive actions~\cite{sweke2021,wang2026qubitloss}. For gate scheduling, AlphaSyndrome and FastSched use RL offline to optimize extraction gate order for repeated execution~\cite{liu2026alphasyndrome,ye2026syndrome}. By contrast, online measurement selection presents a complementary control problem. Even under stationary noise, the value of a measurement depends on what has already been observed, and each decision shapes both the information available later and the errors accumulated along the way. This makes it a sequential information-acquisition task in which obtaining evidence can itself introduce errors. 

Here we address this task by training an RL policy for adaptive stabilizer measurement. At each background step, the policy selects an empty, partial, or complete subset of stabilizers from the observed measurement history. To process the resulting sparse, irregular records, we extend the spatiotemporal graph neural network (STGNN) decoder of our prior work~\cite{wang2026qubitloss} into STGNN-D as a shared backbone for both the policy and the decoder. Specifically, STGNN-D replaces STGNN's single temporal attention with dual temporal attention: a dense branch attends to every background frame, and an added sparse branch attends only to actual measurements of each stabilizer. We jointly train the policy and neural decoder~\cite{torlai2017,varsamopoulos2018,baireuther2018,bausch2024} to maximize the mean logical accuracy over storage, with virtual readouts after every step supplying dense rewards~\cite{wang2026qubitloss}.

Although our formulation applies to any stabilizer code with fixed extraction circuits, we demonstrate it here in circuit-level simulations of rotated surface-code memories. Under the same code, noise model, and storage duration, we benchmark the learned policy against periodic extraction schedules~\cite{haug2026timing} and heuristic baselines, each paired with a decoder trained on its own records. Measuring only 17\% of stabilizers, the policy reduces the storage-averaged logical error probability by about 30\% relative to both optimized periodic extraction and the best heuristic baseline. We further analyze the timing of stabilizer measurements and find that the gaps between successive measurements follow a bimodal distribution that reflects two emergent patterns: sparse inspection of quiet stabilizers and dense follow-up after recent local events. Together, these results establish measurement selection as a trainable component of quantum error correction, enabling the acquisition and interpretation of syndrome information to be optimized jointly.

%% file: sections/framework.tex
\section{Adaptive measurement model}
\label{sec:problem}

\begin{figure}[!t]
 \centering
 \includegraphics[width=\linewidth]{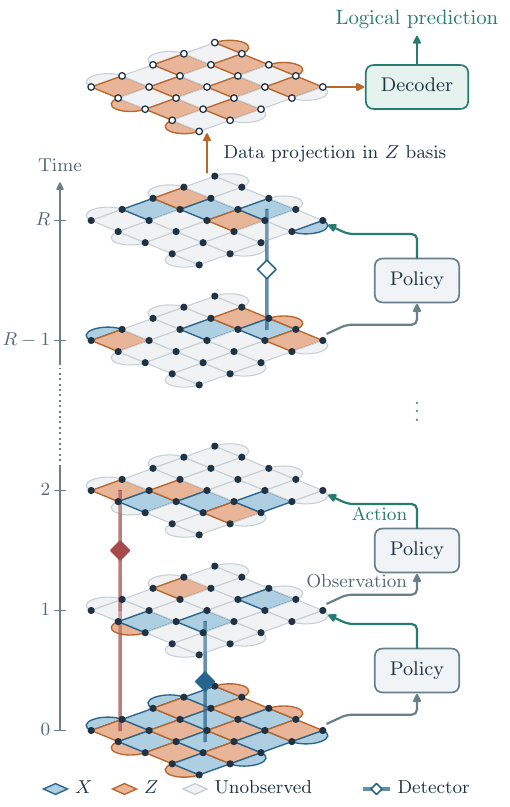}
 \caption{\textbf{Adaptive stabilizer measurements on a distance-5 rotated surface-code Z memory.} Filled black circles represent the 25 data qubits, colored plaquettes mark observed X (blue) and Z (orange) stabilizers, and gray plaquettes mark unobserved stabilizers. From bottom to top, the experiment starts with ideal extraction of all stabilizers at step 0 and progresses through $R$ background steps. At each step, the policy uses the observation history to select a subset of stabilizers to measure next. Vertical links depict representative detectors that compare consecutive measurements of the same stabilizer, including across unobserved steps, with filled diamonds marking differing readings (detector events) and open diamonds marking matching readings. At the top, after step $R$, projective Z-basis readout of the data qubits (open circles) yields the 12 terminal Z-stabilizer parities, which the decoder combines with the measurement history to predict the logical flip.}
 \label{fig:overview}
\end{figure}

\textit{Problem formulation.} We model a quantum error-correcting memory in discrete time, with background steps of fixed duration $\Delta t$ (Fig.~\ref{fig:overview}). Each experiment begins with ideal initialization in $|0_L\rangle$ or $|1_L\rangle$ for a Z memory, or $|\pm_L\rangle$ for an X memory, followed by ideal extraction of all stabilizers to supply the initial observation $o_0$.

During storage, the policy uses the measurement history available at decision step $t=0,\ldots,R-1$,
\begin{equation}
 \hist_t=(o_0,\ldots,o_t).
 \label{eq:history}
\end{equation}
For any stabilizer code with $A$ stabilizers and fixed extraction circuits, the policy selects a binary action mask,
\begin{equation}
 \bm a_t=(a_{t1},\ldots,a_{tA})\in\{0,1\}^{A},
 \label{eq:action}
\end{equation}
where $a_{tj}=1$ schedules measurement of stabilizer $j$ at step $t+1$ and $a_{tj}=0$ skips it, allowing full, partial, or empty extraction. Executing $\bm a_t$ returns the readings of the selected stabilizers as observation $o_{t+1}$ and extends the history for the next decision. Whenever a new reading differs from that stabilizer's most recent measurement, even across unobserved steps, it registers a detector event (Fig.~\ref{fig:overview}). Because the underlying physical state remains hidden, this sequential interaction forms a partially observable Markov decision process (POMDP).

\begin{figure*}[!t]
 \centering
 \includegraphics[width=\textwidth]{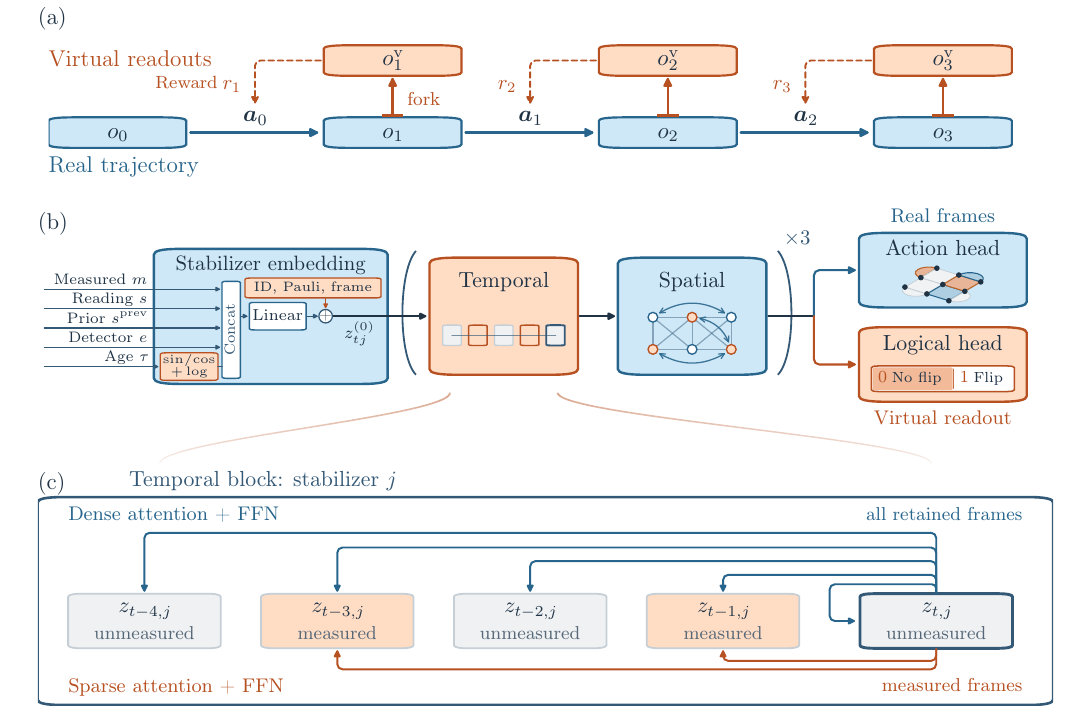}
 \caption{\textbf{Training pipeline and STGNN-D architecture.} (a) Fishbone pipeline~\cite{wang2026qubitloss}. After each real observation $o_t$, an isolated simulator fork performs a virtual readout $o_t^{\mathrm v}$ without perturbing the real trajectory, supplying logical supervision and reward $r_t$ (dashed arrows) for the preceding action $\bm a_{t-1}$. (b) Shared STGNN-D backbone. Each stabilizer's observation features and ID, Pauli, and frame embeddings are encoded into an initial token $z_{tj}^{(0)}$, which passes through three alternating temporal--spatial stages to aggregate history and share evidence across stabilizers. Real frames then feed the action head to select subsequent measurements, whereas virtual readouts feed the logical head to predict logical flips. (c) Dual temporal attention block for stabilizer $j$, shown for an unmeasured current frame $z_{t,j}$. Arrows point from query to keys: the dense branch attends to all retained frames, the sparse branch attends only to measured frames, and learned gates combine their outputs.}
 \label{fig:architecture_pipeline}
\end{figure*}

As in standard quantum memory experiments, no physical correction is applied during storage. Instead, storage ends with a projective readout of the data qubits in the memory basis, and a decoder combines the resulting terminal stabilizer parities with the measurement history to infer the logical flip.

\textit{Surface-code setup and error model.} We demonstrate this formulation on odd-distance-$d$ rotated surface-code memories, which contain $d^2$ data qubits and $A=d^2-1$ stabilizers. At each background step after initialization, every data qubit experiences single-qubit depolarizing idle noise with probability $p_{\mathrm{idle}}=0.003$ before extraction. Selected stabilizers are measured with ancillas using a fixed four-layer N/Z CNOT schedule, with single- and two-qubit depolarizing gate noise $p_1=p_2=0.005$ and ancilla readout flip probability $p_{\mathrm{meas}}=0.005$. Unselected stabilizers omit both gates and ancilla readout within the same time slot, leaving the step duration $\Delta t$ unchanged. All trajectories are simulated with Stim~\cite{gidney2021stim} under the depolarizing-channel conventions in Appendix~\ref{app:simulation}.

\section{Learning framework}
\label{sec:framework}

\textit{Objective and dense rewards.} Since storage duration is not fixed in advance, we optimize the logical accuracy at a stopping time drawn uniformly from steps $1,\ldots,R$, which is equivalent to the mean logical accuracy over those steps. During training, X and Z memories are weighted equally, and the randomly assigned basis is hidden from the policy. Revealing the basis could allow the policy to exploit the reward by measuring only on-basis stabilizers, whereas protecting an unknown logical state requires preserving both conjugate observables. Evaluating one random stopping time per episode, however, gives sparse feedback: each rollout yields only one logical score to credit all preceding actions and only one supervision target for the decoder.

\begin{figure*}[!t]
 \centering
 \includegraphics[width=\textwidth,trim=0 10bp 0 0,clip]{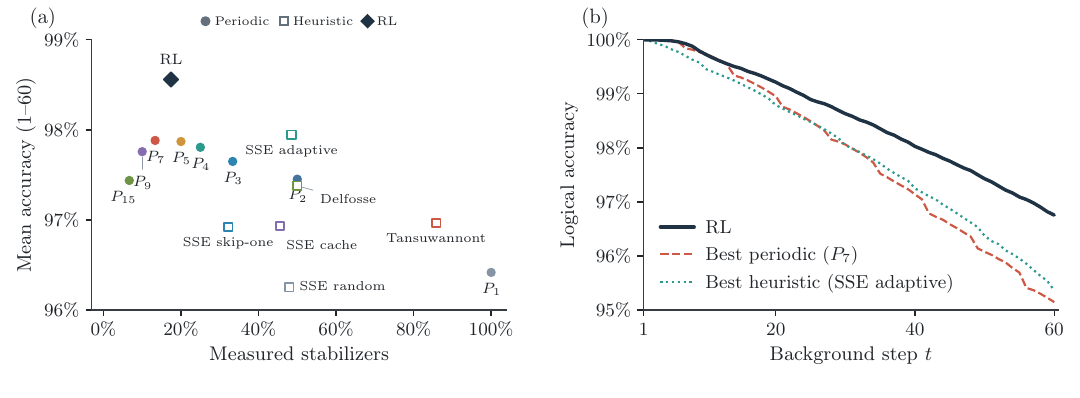}
 \caption{\textbf{Logical performance and measurement overhead for distance-5 rotated surface-code memories ($R=60$).} (a) Mean logical accuracy over steps 1--60 versus the average percentage of measured stabilizers for eight periodic policies, six heuristic policies, and the RL policy. (b) Logical accuracy versus background step for the RL policy alongside the highest-accuracy periodic ($P_7$) and heuristic (SSE adaptive) baselines. Each policy is evaluated with its own trained STGNN-D decoder over $2\times10^5$ episodes.}
 \label{fig:performance}
\end{figure*}

To obtain scores for all stopping times from a single trajectory, we use the fishbone pipeline of our prior work~\cite{wang2026qubitloss} [Fig.~\ref{fig:architecture_pipeline}(a)]. While the real trajectory runs to $R$, an isolated simulator copy performs a virtual terminal readout after each step $t$, producing a virtual observation $o_t^{\mathrm v}$ and ground-truth logical targets without affecting the continuing real trajectory or policy history. Causality is thus preserved, since every measurement decision depends only on real observations available up to that step. Each action $\bm a_{t-1}$ receives reward $r_t$, defined as the logical accuracy at step $t$ averaged over the $d$ representative logical paths of the memory basis (Appendix~\ref{app:architecture}), so maximizing the undiscounted return $\sum_{t=1}^{R}r_t$ maximizes the mean logical accuracy with dense feedback at every step.

\textit{STGNN-D architecture.} Adaptive extraction produces sparse, irregular measurement records with uneven information density across stabilizers and time, which neural decoders built for regular periodic records handle poorly (Appendix~\ref{app:decoder_benchmark}). Recurrent neural decoders such as AlphaQubit and AlphaQubit 2~\cite{bausch2024,senior2025alphaqubit2} must carry earlier evidence through long unmeasured gaps, while STGNN's~\cite{wang2026qubitloss} dense temporal attention lets keys of unmeasured frames compete with actual measurements for attention weight. To address both limitations, we introduce STGNN-D, replacing STGNN's single dense temporal attention with dual temporal attention on a shared backbone that serves both the policy and the decoder [Fig.~\ref{fig:architecture_pipeline}(b)].

At each step, STGNN-D first embeds each stabilizer's observation $o_t$ and passes it to the dual temporal attention block [Fig.~\ref{fig:architecture_pipeline}(c)], where two causal branches operate over that stabilizer's history. The dense branch, retained from STGNN, attends to every background frame, measured or not, so the representation follows elapsed time and the gaps between readings. The added sparse branch attends only to frames in which that stabilizer was actually measured, so its attention weight goes entirely to real readings. Learned gates then fuse the two branch outputs into a single updated representation for each stabilizer.

Each dual temporal block is followed by a spatial block that exchanges information across stabilizers via local message passing and geometric global attention, allowing unmeasured stabilizers to update from measured neighbors; stacking three such temporal--spatial stages forms the shared backbone. On real frames, the action head implements the policy by outputting per-stabilizer Bernoulli measurement probabilities; on virtual readouts, the logical head implements the decoder by combining the backbone with the terminal observation to predict logical flips (Appendix~\ref{app:architecture}). Before pairing STGNN-D with policy learning, we verify its decoding performance under a fixed sparse periodic schedule while still processing every background frame, as required for asynchronous schedules (Appendices~\ref{app:decoder_benchmark} and~\ref{app:baselines}). Under this full-frame forward pass, STGNN-D closes the sparsity-induced accuracy drop of recurrent and ordinary dense-attention decoders and outperforms both belief propagation with ordered statistics decoding (BP-OSD)~\cite{panteleev2021degenerate} and minimum-weight perfect matching (MWPM)~\cite{higgott2025sparse}.

\textit{Joint training.} Because the policy determines the measurement records seen by the decoder while the decoder supplies the rewards guiding the policy, the two must be trained together. We first pretrain the decoder under fixed measurement policies so that its rewards are informative from the outset. We then jointly optimize the policy, decoder, and shared backbone on trajectories generated by the current policy, combining supervised logical-flip decoding with policy-gradient reinforcement learning and entropy regularization (Appendix~\ref{app:architecture}, Table~\ref{tab:network-training}).

%% file: sections/results.tex
\section{Performance and patterns}
\label{sec:results}

\begin{figure*}[!t]
 \centering
 \includegraphics[width=\textwidth,trim=0 4bp 0 4bp,clip]{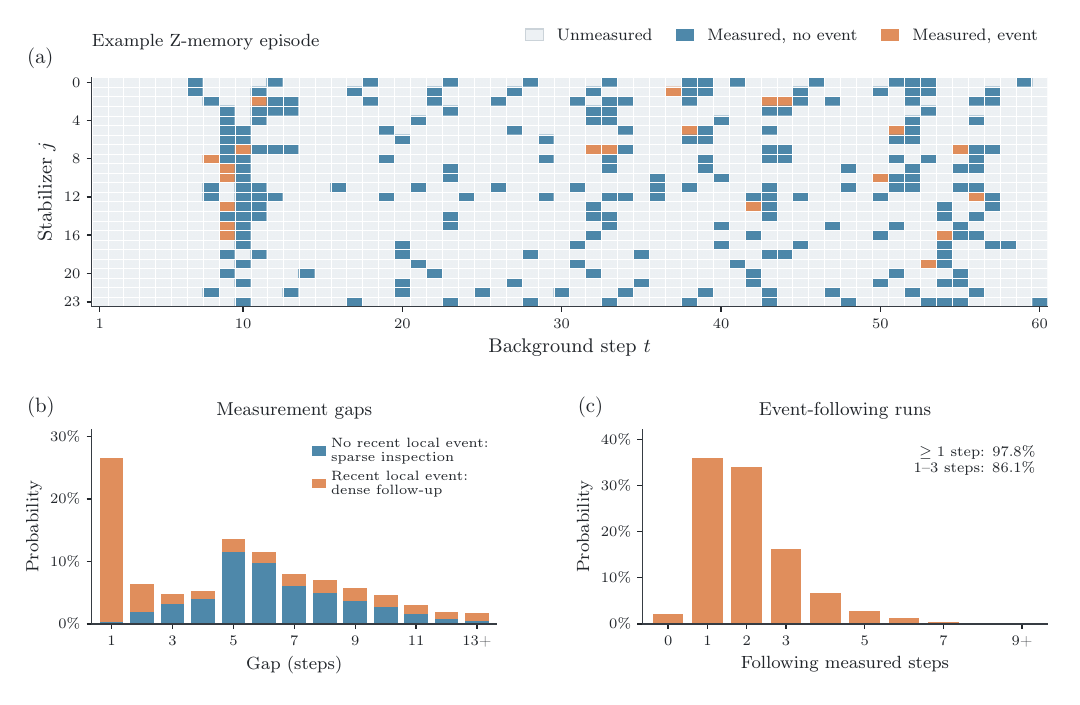}
 \caption{\textbf{Temporal measurement patterns of the RL policy.} (a) Example Z-memory episode across all 24 stabilizers over 60 background steps, showing unmeasured steps alongside measurements with and without detector events. (b) Stacked distribution of gaps between successive measurements of the same stabilizer, split by whether a recent local detector event occurred. An event is counted as recent and local if it appeared on that stabilizer or a shared-data neighbor within the three-step window ending at the start of the gap. (c) Distribution of consecutive follow-up measurements of the same stabilizer immediately after a detector event, excluding the event step itself, so that zero indicates the next step is unmeasured. Panels (b) and (c) are aggregated over $5\times10^4$ episodes from the RL policy in Fig.~\ref{fig:performance}. Initial gaps starting from step 0, as well as gaps or follow-up runs truncated at the end of the episode, are excluded.}
 \label{fig:patterns}
\end{figure*}

\textit{Performance against baselines.} We benchmark the learned policy against eight synchronous periodic schedules and six heuristic policies on $d=5$ rotated surface-code memories over $R=60$ steps under the same noise model. A periodic policy $P_k$ measures all stabilizers together every $k$ background steps. The heuristic policies adapt selective syndrome extraction (SSE)~\cite{shah2025selective}, spatial alternation~\cite{delfosse2020short}, and adaptive syndrome repetition~\cite{tansuwannont2023adaptive} to continuous surface-code memory (Appendix~\ref{app:baselines}). For a fair comparison, each baseline is paired with an STGNN-D decoder of the same architecture and capacity, trained on that baseline's own records.

Figure~\ref{fig:performance}(a) compares all policies by their mean logical accuracy and average percentage of measured stabilizers, defined relative to measuring all $A=24$ stabilizers at every step. Among periodic schedules, accuracy varies nonmonotonically with the extraction rate, peaking at $P_7$ ($97.88\%$ at $13\%$ measured). Measuring more frequently, as in $P_1$, suffers from excessive extraction noise, whereas the long gaps in $P_{15}$ allow too many idle errors to accumulate unobserved. Most heuristic policies measure substantially more stabilizers than $P_7$ yet still achieve lower accuracy. Only SSE adaptive surpasses $P_7$, reaching $97.95\%$ mean accuracy by triggering local measurements on detector events, but at the cost of measuring $49\%$ of stabilizers. By contrast, the learned policy outperforms every periodic and heuristic baseline while measuring only $17\%$ of stabilizers. It reaches a mean logical accuracy of $98.56\%$, reducing the storage-averaged logical error probability by about $30\%$ relative to both $P_7$ and SSE adaptive.

Figure~\ref{fig:performance}(b) tracks the learned policy alongside $P_7$ and SSE adaptive over the 60-step storage horizon. The learned policy and $P_7$ nearly coincide over the first dozen steps, after which the learned policy pulls steadily ahead and widens its margin throughout storage. SSE adaptive starts below both because it measures from the first step, overtakes $P_7$ midway through storage, and remains well below the learned policy. By step 60, the learned policy reaches $96.76\%$ logical accuracy, leading SSE adaptive and $P_7$ by $1.4$ and $1.6$ percentage points, respectively.

%% file: sections/policy_structure.tex
\textit{Emergent measurement patterns.} Although no schedule is prescribed, the learned policy self-organizes into a clear spatiotemporal pattern [Fig.~\ref{fig:patterns}(a)]. After ideal initialization, it leaves steps 1--6 empty in every evaluated episode and begins its earliest measurements at step 7, matching the timescale of $P_7$. Rather than executing synchronous full rounds like $P_7$, however, the policy staggers measurements asynchronously across quiet stabilizers. When a detector event occurs, the policy repeats measurements on that stabilizer and its shared-data neighbors for a few consecutive steps before returning to sparse sampling.

Quantitatively, the gaps between successive measurements of a stabilizer follow a bimodal distribution, with a sharp peak at a single step and a broader peak near five steps [Fig.~\ref{fig:patterns}(b)]. To separate these two modes, we group each gap by whether that stabilizer or a shared-data neighbor experienced a detector event within the preceding three-step window. This split reveals two distinct measurement regimes. Without a recent local event, gaps cluster at five to seven steps, corresponding to sparse inspection on the timescale of the highest-accuracy periodic schedules. After a recent local event, by contrast, the policy switches to dense follow-up, most often measuring again at the very next step. Immediately following an event on a given stabilizer, it is remeasured on the next step in $98\%$ of cases, typically for one to three consecutive steps [Fig.~\ref{fig:patterns}(c)].

This combination of sparse inspection and dense follow-up has a natural physical interpretation. In quiet regions, the policy measures stabilizers on a timescale comparable to $P_7$, limiting the noise introduced by syndrome extraction. Once a detector event occurs, however, its physical origin remains uncertain, since a single fault during extraction can affect both the data qubits and the recorded outcome. Rapid remeasurement of the same stabilizer tests whether the observed change persists in time, while measurements of neighboring stabilizers probe spatial correlations in the syndrome and help localize the error. By gathering complementary information in time and space around detector events, the policy achieves high logical accuracy at low measurement overhead [Fig.~\ref{fig:performance}(a)].

%% file: sections/discussion.tex
\section{Discussion}
\label{sec:discussion}

In this work, we have used reinforcement learning to train an adaptive stabilizer-measurement policy that improves logical memory protection at low measurement overhead. Rather than relying on a fixed schedule or hand-designed heuristics, the policy optimizes directly for logical accuracy and balances idle errors against extraction noise through their effect on decoding. This optimization gives rise to sparse inspection of quiet stabilizers and dense follow-up after recent local events. Supporting such adaptive schedules in practice relies on the STGNN-D backbone, whose dual temporal attention processes the resulting sparse, irregular records for both the policy and the decoder. More broadly, these results frame quantum error correction as sequential information acquisition in a setting where obtaining evidence can itself introduce errors.

Bringing this approach to quantum hardware will require more realistic noise models that capture spatial variations and temporal drift across a device. Under such drifting conditions, adaptive measurement selection could also be paired with syndrome-driven control calibration~\cite{sivak2026control,gong2026selfcalibrating} and noise-adaptive decoding~\cite{bhardwaj2025drifting}. Practical deployment must further account for actual circuit durations and classical feedback latency, with the policy running in real time on a dedicated controller. Beyond rotated surface codes, our framework can be extended to other stabilizer codes, such as quantum low-density parity-check codes, once their stabilizers, extraction circuits, and logical observables are specified. Finally, moving from memory storage to fault-tolerant logical operations remains an important direction for future work.

%% file: sections/appendix.tex
\section{Simulation details}
\label{app:simulation}

Memory trajectories are simulated with Stim~\cite{gidney2021stim}, using the initialization, background evolution, extraction circuits, and terminal readout defined in Sec.~\ref{sec:problem}. All measurement policies, learned, periodic, and heuristic, share the same physical circuit and noise model.

Depolarizing probabilities give the total probability of a nonidentity Pauli error. For a single qubit,
\begin{equation}
 \mathcal D_1(p)(\rho)=(1-p)\rho+\frac{p}{3}
      \sum_{P\in\{X,Y,Z\}}P\rho P,
\end{equation}
and $\mathcal D_2(p)$ assigns total probability $p$ uniformly to the 15 nonidentity two-qubit Paulis.

Within one background step, $\mathcal D_1(p_{\mathrm{idle}})$ first acts on every data qubit, including steps with no extraction. Each extracted stabilizer then resets its ancilla, and X-type stabilizers apply Hadamard gates before and after the CNOT layers, each followed by $\mathcal D_1(p_1)$. Each of the four CNOT layers is followed by $\mathcal D_2(p_2)$ on its qubit pairs. A bit flip with probability $p_{\mathrm{meas}}$ precedes each ancilla measurement. Data qubits receive no additional noise during the extraction layers, so all background decoherence enters through $p_{\mathrm{idle}}$.

Table~\ref{tab:parameters} lists the numerical values. Detector error models for the classical decoders are generated from the same memory circuits.

\begin{table}[!h]
\caption{Simulation parameters for the rotated surface-code memory.}
\label{tab:parameters}
\begin{ruledtabular}
\begin{tabular}{p{0.66\columnwidth}r}
Parameter & Value\\
\hline
Code distance $d$ & $5$\\
Number of stabilizers $A$ & $24$\\
Horizon $R$ & $60$\\
Idle error probability $p_{\mathrm{idle}}$ & $0.003$\\
Gate and readout errors $p_1=p_2=p_{\mathrm{meas}}$ & $0.005$\\
\end{tabular}
\end{ruledtabular}
\end{table}

\section{Network and training implementation}
\label{app:architecture}

The STGNN-D network in Fig.~\ref{fig:architecture_pipeline} consists of an input embedder, a shared stack of temporal--spatial stages, and separate action and logical heads, which implement the policy and decoder, respectively. Algorithm~\ref{alg:network} outlines how an observation frame $o_{tj}$ passes through the backbone and the appropriate output head. Each stage maintains one representation per stabilizer; temporal histories and code geometry enter through the corresponding attention modules. Network dimensions and representative training hyperparameters are listed in Table~\ref{tab:network-training}.

\begin{table}[!t]
\caption{STGNN-D architecture and representative joint-training settings.}
\label{tab:network-training}
\begin{ruledtabular}
\begin{tabular}{p{0.66\columnwidth}r}
Parameter & Value\\
\hline
\multicolumn{2}{l}{\textit{Network}}\\
Hidden width $D$ & $256$\\
Temporal--spatial stages & $3$\\
Temporal/spatial blocks per stage & $1/1$\\
Heads per temporal/spatial attention & $8/8$\\
Feed-forward expansion factor & $2$\\
Geometric embedding width & $48$\\
Readout convolutional layers & $6$\\
Total parameters & 12M\\
\multicolumn{2}{l}{\textit{Training}}\\
Learning rate & $10^{-5}$\\
Batch size $B$ & $4096$\\
Loss weights $(\lambda_{\mathrm L},\lambda_{\mathrm{RL}})$ & $(1,1)$\\
Entropy coefficient $\beta$ & $10^{-5}$\\
Return discount $\gamma$ & $1$\\
Focal loss $(\alpha,\gamma_f)$ & $(0.5,2)$\\
\end{tabular}
\end{ruledtabular}
\end{table}

\par\medskip
\noindent\begin{minipage}{\columnwidth}
\refstepcounter{algorithm}
\label{alg:network}
\hrule height 0.8pt
\vspace{4pt}
\textbf{Algorithm \thealgorithm}\quad STGNN-D forward pass
\par\vspace{4pt}\hrule\vspace{4pt}
\begin{algorithmic}[1]
\State $z\gets\operatorname{InputEmbedding}(o_{tj})$
\For{$l=1,\ldots,3$}
  \State $\delta_{\mathrm d}\gets\operatorname{DenseTemporal}_l(z)$
  \State $\delta_{\mathrm s}\gets\operatorname{SparseTemporal}_l(z)$
  \State $z\gets\operatorname{GatedMerge}_l(z,\delta_{\mathrm d},\delta_{\mathrm s})$
  \State $z\gets\operatorname{LocalGNN}_l(z)$
  \State $z\gets\operatorname{SpatialAttention}_l(z)$
\EndFor
\If{the frame is real or initial}
  \State \Return $\operatorname{ActionHead}(z)$ \Comment{action logits}
\Else
  \State \Return $\operatorname{LogicalHead}(z)$ \Comment{logical-flip logits}
\EndIf
\end{algorithmic}
\vspace{4pt}\hrule height 0.8pt
\end{minipage}
\par\medskip

\textit{Input embedding.} For stabilizer $j$ at real step $t$, the raw feature tuple is
\begin{equation}
 o_{tj}=(m_{tj},s_{tj},s^{\mathrm{prev}}_{tj},e_{tj},\tau_{tj}),
 \label{eq:features}
\end{equation}
where $m$ is the measurement flag, $s$ the present reading if measured, $s^{\mathrm{prev}}$ the preceding actual reading, $e$ their exclusive OR, and $\tau$ the age before updating the current reading. When $m=0$, the $s$ and $e$ slots hold zeros, and the flag $m$ marks them as unavailable. The persistent preceding reading is updated only when the stabilizer is actually measured. Age advances in background time and is reset after a real measurement.

The age is represented by 16 sinusoidal features and $\log(1+\tau)/\log(R+1)$, then concatenated with the other four channels and projected to width $D$. Learned stabilizer-index and Pauli-kind embeddings identify the stabilizer, while frame-type embeddings distinguish initial, real, and virtual frames. Terminal stabilizer parities incompatible with the readout basis are marked unavailable.

\textit{Dual temporal attention.} Two independent causal attention branches~\cite{vaswani2017} operate on each stabilizer's history, with rotary position embeddings~\cite{su2024} on queries and keys. The dense branch uses every background frame, as in STGNN; the sparse branch uses every actual measurement, whether or not it produced a detector event.

In a temporal block with current input $z$, each branch $b\in\{\mathrm d,\mathrm s\}$ computes
\begin{align}
 u_b&=z+\operatorname{Attn}_b(\LN_b(z);\mathcal K_b,\mathcal V_b),\nonumber\\
 v_b&=u_b+\operatorname{FFN}_b(\LN'_b(u_b)),\qquad
 \delta_b=v_b-z.
 \label{eq:branches}
\end{align}
The branches have separate projections, normalizations, and feed-forward networks. Queries retrieve keys only from the same stabilizer, including the current token when eligible. An unmeasured current stabilizer queries its existing sparse memory without adding a new sparse entry. DenseTemporal and SparseTemporal in Algorithm~\ref{alg:network} compute the corrections in Eq.~\eqref{eq:branches}.

GatedMerge combines these corrections as
\begin{align}
 c&=\concat(z,\delta_{\mathrm d},\delta_{\mathrm s}),\nonumber\\
 g_b&=\operatorname{sigmoid}(W_b c+b_b),\nonumber\\
 z'&=z+g_{\mathrm d}\odot\delta_{\mathrm d}
       +g_{\mathrm s}\odot\delta_{\mathrm s}.
 \label{eq:gate}
\end{align}
The gates weight the two branch corrections independently. If the sparse record has no valid key, its entire correction is zero. At each layer, cached keys and values are projected from that layer's historical inputs. Deeper sparse representations incorporate information from earlier dense and spatial blocks.

\textit{Local spatial message passing.} Distinct stabilizers are connected whenever they share at least one data qubit, including pairs of different Pauli type. For a directed edge $k\to i$, the feature vector $\phi_{ki}$ contains signed displacement, source and target Pauli kinds, and the number of shared data qubits. Let $\mathcal G_i$ denote the neighbors of stabilizer $i$. A learned edge projection $f_e$ and message network give
\begin{align}
 m_{ki}&=\operatorname{MLP}_{m}\!\left(\concat(\LN(z_k),f_e(\phi_{ki}))\right),\nonumber\\
 u_i&=z_i+W_g\frac{1}{|\mathcal G_i|}
                      \sum_{k\in\mathcal G_i}m_{ki}.
 \label{eq:spatial_messages}
\end{align}
A normalized feed-forward residual follows this aggregation. All messages use the pre-update representations, giving one simultaneous exchange of local evidence per spatial block.

\textit{Global spatial attention.} Multi-head self-attention then connects all stabilizer representations. Each pair is described by its two coordinates, signed offset, Manhattan distance, and whether the Pauli kinds differ. A shared geometric embedder maps these features to $g_{ik}$. Each spatial block projects this vector to a bias $b^{(h)}_{ik}=w_h^Tg_{ik}+c_h$ for attention head $h$, added to the content-based attention logits before softmax. The attention update and subsequent feed-forward network each use a normalized residual connection. Both spatial operations include unmeasured stabilizers.

\textit{Action head.} A shared multilayer perceptron maps each final real stabilizer representation $z_{tj}$ to two logits, for skipping or measuring stabilizer $j$ at the next background step. The measurement probability is
\begin{equation}
 p_{tj}=\bigl[\operatorname{softmax}(\operatorname{MLP}_{\mathrm{act}}(z_{tj}))\bigr]_1,
 \label{eq:action-head}
\end{equation}
and Eq.~\eqref{eq:policy} below combines these probabilities into the action distribution.

\textit{Logical head.} At a virtual readout, the shared backbone incorporates the terminal stabilizer parities compatible with the readout basis. A geometric readout inspired by AlphaQubit~\cite{bausch2024} maps the final stabilizer representations to data qubits. For data qubit $q$, let $\tilde z_{q,1},\ldots,\tilde z_{q,4}$ denote its neighboring-stabilizer vectors in a fixed directional order, with a learned boundary token replacing geometrically absent neighbors. Their concatenation gives
\begin{equation}
 u_q=f_{\mathrm{cd}}\!\left(\concat(\tilde z_{q,1},\ldots,\tilde z_{q,4})\right),
 \label{eq:check-to-data}
\end{equation}
where $f_{\mathrm{cd}}$ is a two-layer perceptron of widths $4D\to2D\to D$, with GELU activations. The vectors $u_q$ form a spatial grid $Y^{(0)}$ with learned perimeter padding. Six convolutional layers and a final linear projection produce
\begin{align}
 Y^{(n)}&=\LN\!\left[\operatorname{GELU}\!\left(\operatorname{Conv}^{(n)}_{3\times3}(Y^{(n-1)})\right)\right],\nonumber\\
 y_q&=W_{\mathrm{out}}Y^{(6)}_{\mathbf r_q}+b_{\mathrm{out}},
 \label{eq:grid-readout}
\end{align}
for $n=1,\ldots,6$, where $\mathbf r_q$ is the grid position of data qubit $q$ and layer normalization acts on its feature channels.

For representative logical path $\mathcal P_{bk}$ in basis $b\in\{X,Z\}$, the head averages the data representations and adds a learned basis embedding $E_b$:
\begin{align}
 v_{bk}&=\frac{1}{d}\sum_{q\in\mathcal P_{bk}}y_q+E_b,\nonumber\\
 L_{bk}&=W_{\mathrm{log}}\operatorname{ResMLP}(v_{bk})+b_{\mathrm{log}}\in\mathbb R^2.
 \label{eq:logical-head}
\end{align}
The residual perceptron and binary classifier produce logical-flip logits for all $d$ paths in both bases. Virtual readouts discard their temporary representations and history updates; only initial and real frames update the persistent temporal state.

\textit{Joint-training objective and optimization.} The policy factorizes independently over stabilizers,
\begin{equation}
 \pi_\theta(\bm a_t\mid\hist_t)=\prod_{j=1}^{A}p_{tj}^{a_{tj}}(1-p_{tj})^{1-a_{tj}},
 \label{eq:policy}
\end{equation}
where $p_{tj}$ is given by Eq.~\eqref{eq:action-head}. For a batch of $B$ episodes, let $G_{it}=\sum_{u=t+1}^{R}r_{iu}$ be the undiscounted return following action $\bm a_{it}$. The leave-one-out advantage is
\begin{equation}
 A_{it}=G_{it}-\frac{1}{B-1}\sum_{i'\ne i}G_{i't},
 \label{eq:loo}
\end{equation}
which reduces gradient variance without biasing the gradient. The REINFORCE policy loss~\cite{williams1992,sutton2018} is
\begin{equation}
 \loss_{\mathrm{RL}}\propto-\sum_{i,t}A_{it}\log\pi_\theta(\bm a_{it}\mid\hist_{it}),
 \label{eq:reinforce}
\end{equation}
with $A_{it}$ held constant during differentiation. The combined joint-training loss is
\begin{equation}
 \loss=\lambda_{\mathrm L}\loss_{\mathrm{logical}}
      +\lambda_{\mathrm{RL}}\loss_{\mathrm{RL}}-\beta\mathcal S,
 \label{eq:joint}
\end{equation}
where $\lambda_{\mathrm L}$, $\lambda_{\mathrm{RL}}$, and $\beta\geq0$ weight the three terms, $\loss_{\mathrm{logical}}$ is a focal loss~\cite{lin2017} on the virtual logical-parity targets, and $\mathcal S$ is the mean binary entropy of the per-stabilizer Bernoulli probabilities $p_{tj}$ to encourage exploration. All parameters are updated jointly using AdamW~\cite{loshchilov2019} with learning-rate warmup and cosine decay (Table~\ref{tab:network-training}).

\section{Logical decoder benchmark}
\label{app:decoder_benchmark}

We benchmark the decoders under a fixed sparse periodic policy, so all decoders receive identical records and their differences reflect decoding alone. The memory uses the noise model of Appendix~\ref{app:simulation}. Following the ideal initial extraction, all stabilizers are measured with ancillas only at $t=7,14,\ldots,56$ over $R=60$ steps ($P_7$).

\begin{figure}[!t]
\centering
\includegraphics[width=\columnwidth]{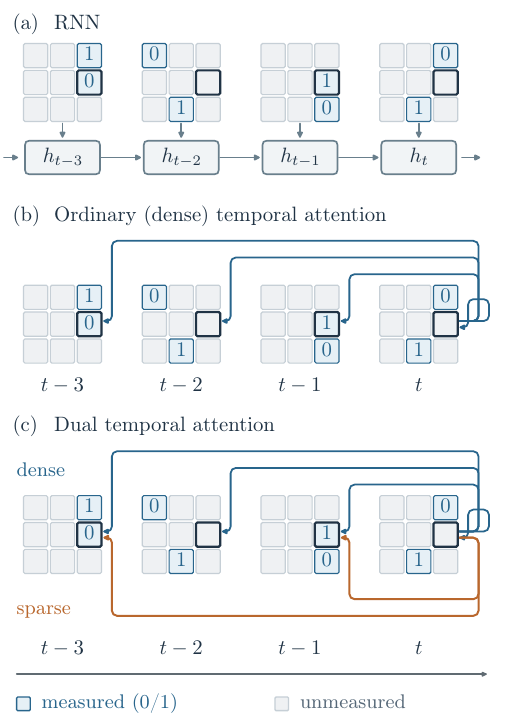}
\caption{Temporal processing of sparse, irregular measurements. Each row shows the same schematic stabilizer record, with one stabilizer outlined in black. (a) An RNN, as in AlphaQubit 2, carries evidence through successive hidden states $h_t$, including steps without a new reading for that stabilizer. (b) Ordinary (dense) temporal attention, as in STGNN, queries both measured and unmeasured frames of that stabilizer. (c) Dual temporal attention, as in STGNN-D, adds a sparse branch that queries only measured frames (both 0 and 1) alongside the dense branch. Arrows in (b) and (c) point from query to keys.}
\label{fig:temporal_comparison}
\end{figure}

We compare STGNN-D with MWPM implemented using PyMatching~\cite{higgott2025sparse}, BP-OSD~\cite{panteleev2021degenerate}, and neural decoders adapted from AlphaQubit 2 (RNN-based)~\cite{senior2025alphaqubit2} and STGNN (Transformer-based, our prior work)~\cite{wang2026qubitloss}. We use BP-OSD with up to 50 belief-propagation iterations and a high OSD order of 30, providing a strong classical baseline that prioritizes decoding accuracy over computational efficiency. The neural decoders are trained on $P_7$ records with the virtual-readout supervision of Sec.~\ref{sec:framework}.

In the standard input, each decoder runs at every background frame; we call this a full-frame forward pass. Under a generic adaptive policy, this input is unavoidable: a step generally measures some stabilizers and leaves others unmeasured, so no frame can be dropped without discarding actual readings, and the decoder has to handle unmeasured stabilizers throughout the record [Fig.~\ref{fig:temporal_comparison}]. AlphaQubit 2 carries earlier evidence through recurrent updates at unmeasured steps, and STGNN attends to measured and unmeasured frames alike with dense temporal attention. As a reference for these two architectures, we also evaluate a skip-empty forward pass, which skips empty steps: the decoder updates its persistent state only at extraction steps, with the same background noise, measurement ages, and virtual readouts at every step. This removes the sparsity of the input, which is possible only because $P_7$ is synchronous. We train a separate network for each architecture and forward pass.

\begin{figure}[!htbp]
\centering
\includegraphics[width=\columnwidth]{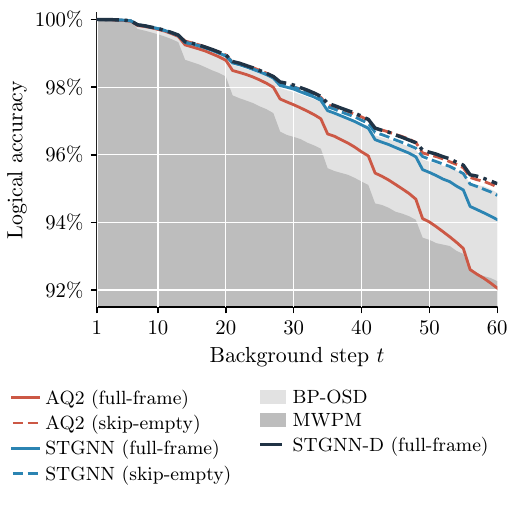}
\caption{Logical decoding accuracy under $P_7$ for distance-5 rotated surface-code memories ($R=60$). AlphaQubit 2 (AQ2) and STGNN use either a full-frame forward pass at every background frame (solid) or a skip-empty forward pass only at extraction steps (dashed), while STGNN-D (dash-dotted) uses a full-frame forward pass; each neural decoder is trained separately. Shaded gray regions show the classical baselines (BP-OSD and MWPM). Neural decoders use $2\times10^5$ episodes with X and Z memories weighted equally; classical baselines use over $10^6$ samples per basis and stopping step.}
\label{fig:decoder_benchmark}
\end{figure}

Figure~\ref{fig:decoder_benchmark} shows logical accuracy versus background step, and Table~\ref{tab:decoder_benchmark} reports its mean over steps $1$--$60$ and its value at step 60. Neural accuracy averages the representative logical paths, as in the training reward, and X and Z memories receive equal weight. Each neural decoder is evaluated on $10^5$ episodes per basis; each classical baseline uses over $10^6$ samples per basis and stopping step.

With a full-frame forward pass, AlphaQubit 2 and STGNN fall well below BP-OSD. With a skip-empty forward pass, both match or surpass BP-OSD, so both architectures decode well when every input frame contains measurements, and their deficit comes from sparsity. STGNN-D closes this gap with a full-frame forward pass by combining both branches. Its mean and final accuracies, $97.882\%$ and $95.147\%$, are the highest of all seven decoders, achieved on the full record.

It is worth noting that STGNN with a skip-empty forward pass attends only to measured frames and still comes close to STGNN-D; one may therefore ask whether STGNN-D's sparse branch alone is sufficient. It suffices here only because $P_7$ is synchronous, so an unmeasured step contains no new measurements anywhere on the code. Under asynchronous policies, however, spatial blocks pass evidence from measured neighbors into unmeasured stabilizers, and STGNN-D's dense branch is needed to carry those neighbor-updated representations to later steps.

\begin{table}[!htbp]
\caption{Logical decoding accuracy (\%) under $P_7$ for the decoders in Fig.~\ref{fig:decoder_benchmark}. Mean values average steps 1--60, with X and Z memories weighted equally.}
\label{tab:decoder_benchmark}
\begin{ruledtabular}
\begin{tabular}{lrr}
Decoder & Mean & Step 60\\
\hline
\input{figures/decoder_benchmark_rows}
\end{tabular}
\end{ruledtabular}
\end{table}

\section{Measurement baselines}
\label{app:baselines}

We compare synchronous periodic extraction and the heuristic policies below. Each policy is paired with an STGNN-D decoder trained on the records that policy produces, using the environment of Sec.~\ref{sec:problem}. In the periodic scan, MWPM and BP-OSD serve as classical baselines, establishing the advantage of the neural decoder. We report logical accuracy versus background step and its mean over steps 1--60, with X and Z memories equally weighted.

\subsection{Synchronous periodic extraction}

\begin{figure*}[!t]
 \centering
 \includegraphics[width=\textwidth]{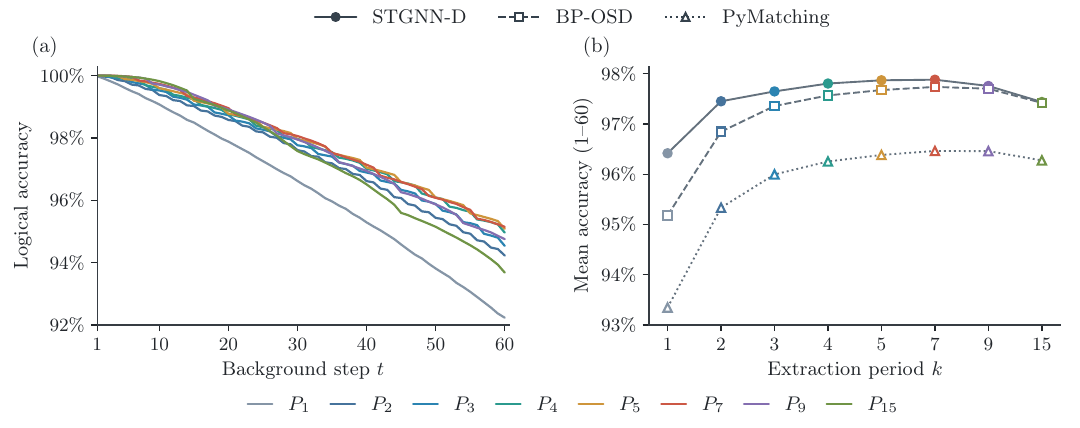}
 \caption{Synchronous periodic measurement policies for distance-5 rotated surface-code memories ($R=60$), with X and Z memories weighted equally. (a) Logical accuracy versus background step for STGNN-D. (b) Mean logical accuracy over steps 1--60 versus extraction period $k$ for STGNN-D, BP-OSD, and MWPM (PyMatching). Each period uses its own trained STGNN-D decoder evaluated over $2\times10^5$ episodes; classical baselines use at least $10^6$ (MWPM) and $2.5\times10^5$ (BP-OSD) samples per basis and stopping step.}
 \label{fig:periodic_baselines}
\end{figure*}

The periodic policy $P_k$ measures all stabilizers together at steps $k,2k,\ldots$, following the ideal initial extraction. Figure~\ref{fig:periodic_baselines} compares $k=1,2,3,4,5,7,9,15$ using STGNN-D, BP-OSD, and MWPM decoding.

Accuracy peaks at an intermediate period, where reduced extraction noise is balanced against the accumulation of unobserved errors, in agreement with Ref.~\cite{haug2026timing}. With STGNN-D, the mean accuracy is highest at $P_7$, $97.88\%$, and periods from $P_4$ to $P_9$ lie within $0.13$ percentage points of it. Measuring at every step lowers the mean to $96.42\%$. Both classical decoders peak at the same period, and the neural decoder is more accurate at every period shown. The broad optimum around $P_7$ makes it the natural periodic reference for the main comparison.

\subsection{Heuristic measurement policies}

Several of the heuristic policies below were originally proposed for other codes, tasks, or noise models. We adapt each from its published description to continuous rotated surface-code memory using its published parameters or natural surface-code analogs, so that every heuristic and the learned policy share the same circuit and noise model, each evaluated with an STGNN-D decoder trained separately on its own records.

\begin{figure*}[!t]
 \centering
 \includegraphics[width=\textwidth]{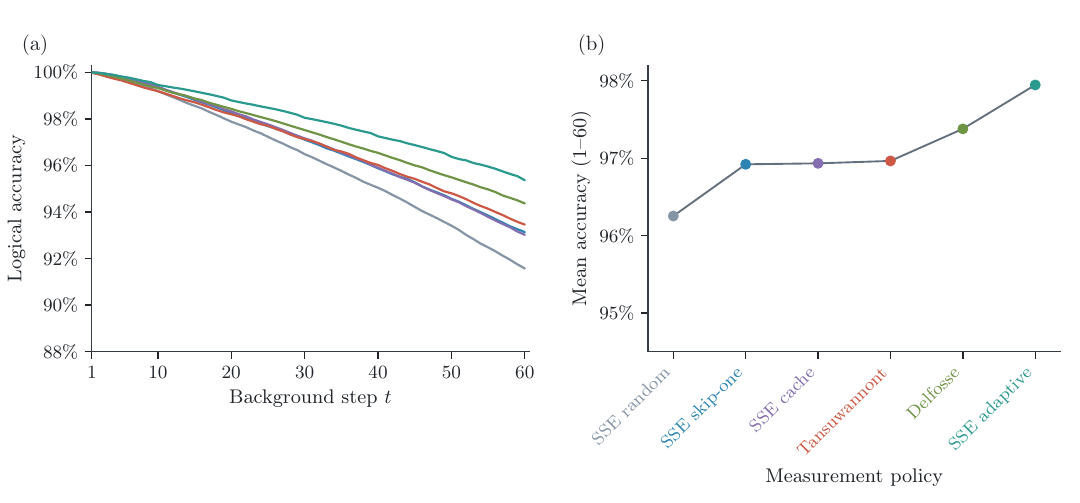}
 \caption{Heuristic measurement policies for distance-5 rotated surface-code memories ($R=60$), with X and Z memories weighted equally. (a) Logical accuracy versus background step. (b) Mean logical accuracy over steps 1--60, ordered by increasing mean accuracy; colors match policies across both panels. Each policy uses its own trained STGNN-D decoder evaluated over $2\times10^5$ episodes.}
 \label{fig:manual_baselines}
\end{figure*}

Figure~\ref{fig:manual_baselines} compares the six heuristic policies described below. SSE adaptive has the highest mean accuracy over steps 1--60, at $97.95\%$, and reaches $95.36\%$ at step 60.

\subsubsection{Selective syndrome extraction}

The four SSE variants adapt Shah's selective syndrome extraction policies~\cite{shah2025selective}. Each begins with a nonempty random subset.

\textit{SSE random subset.} At each background step, draw $q$ uniformly from $[0.25,0.75]$ and select $\max(1,\lfloor Aq\rfloor)$ of the $A$ stabilizers uniformly without replacement. Draws are independent across steps and episodes. The same sampler supplies random subsets to the other SSE variants.

\textit{SSE adaptive neighborhood.} The next step measures every stabilizer with a detector event and all stabilizers sharing data support with it, including stabilizers of the other Pauli type. If this set is empty, use the random-subset rule above. Our adaptation uses temporal detector events as the trigger and adds a full extraction every $2d$ background steps to ensure periodic coverage.

\textit{SSE skip-one.} After a nonempty extraction with no detector events, skip exactly one background step, then resume measurement with a new random subset. Otherwise, draw a new random subset for the next step.

\textit{SSE cache.} For each measured stabilizer, sum its current raw bit and the cached raw bits of distinct stabilizers sharing its data support. An even sum places that stabilizer in a holdout set. All decisions read the old cache, after which only measured entries are updated. Draw the next random subset from the holdout complement, capping its size by availability. If at least half the stabilizers are held out, skip one step. The holdout is consumed once; an empty step creates no new holdout.

\subsubsection{Delfosse spatial alternation}

We adapt the surface-code grouping of Delfosse and Reichardt~\cite{delfosse2020short} into a continuous two-group schedule. One group contains Z stabilizers in odd plaquette rows and on the lower boundary; its X stabilizers follow by a clockwise $90^\circ$ rotation with Pauli types exchanged. The second group is the complement, and successive background steps alternate between them.

\subsubsection{Tansuwannont strong stopping rule}

From consecutive complete raw syndrome vectors, form a difference string with a one whenever adjacent vectors differ. We apply the strong stopping rule of Tansuwannont, Pato, and Brown~\cite{tansuwannont2023adaptive}: with $t_c=\lfloor(d-1)/2\rfloor$, stop if the string contains $t_c$ nonoverlapping pairs $11$, or if a maximal zero run of length $\gamma$ satisfies $\alpha+\beta+\gamma\geq t_c$. To obtain $\alpha$ and $\beta$, remove that zero run and its immediately adjacent bounding ones; on either remaining side, sum $\lceil n/2\rceil$ over runs of $n$ ones. The initial syndrome vector at step 0 is excluded.

Our memory adaptation divides time into blocks of $L=\lfloor(t_c+3)^2/4\rfloor-1$ steps ($L=5$ at $d=5$). Each block measures all stabilizers until stopping, then idles for its remaining steps. Only the stopping-rule history restarts between blocks; the memory and decoder state continue, without physical correction.

%% file: figures/decoder_benchmark_rows.tex
MWPM & 96.463 & 92.266\\
BP-OSD & 97.739 & 94.879\\
AlphaQubit 2 (full-frame) & 96.971 & 92.059\\
AlphaQubit 2 (skip-empty) & 97.857 & 95.053\\
STGNN (full-frame) & 97.628 & 94.084\\
STGNN (skip-empty) & 97.788 & 94.802\\
STGNN-D (full-frame) & 97.882 & 95.147\\

%% file: main.bbl
\begin{thebibliography}{37}%
\makeatletter
\providecommand \@ifxundefined [1]{%
 \@ifx{#1\undefined}
}%
\providecommand \@ifnum [1]{%
 \ifnum #1\expandafter \@firstoftwo
 \else \expandafter \@secondoftwo
 \fi
}%
\providecommand \@ifx [1]{%
 \ifx #1\expandafter \@firstoftwo
 \else \expandafter \@secondoftwo
 \fi
}%
\providecommand \natexlab [1]{#1}%
\providecommand \enquote  [1]{``#1''}%
\providecommand \bibnamefont  [1]{#1}%
\providecommand \bibfnamefont [1]{#1}%
\providecommand \citenamefont [1]{#1}%
\providecommand \href@noop [0]{\@secondoftwo}%
\providecommand \href [0]{\begingroup \@sanitize@url \@href}%
\providecommand \@href[1]{\@@startlink{#1}\@@href}%
\providecommand \@@href[1]{\endgroup#1\@@endlink}%
\providecommand \@sanitize@url [0]{\catcode `\\12\catcode `\$12\catcode
  `\&12\catcode `\#12\catcode `\^12\catcode `\_12\catcode `\%12\relax}%
\providecommand \@@startlink[1]{}%
\providecommand \@@endlink[0]{}%
\providecommand \url  [0]{\begingroup\@sanitize@url \@url }%
\providecommand \@url [1]{\endgroup\@href {#1}{\urlprefix }}%
\providecommand \urlprefix  [0]{URL }%
\providecommand \Eprint [0]{\href }%
\providecommand \doibase [0]{https://doi.org/}%
\providecommand \selectlanguage [0]{\@gobble}%
\providecommand \bibinfo  [0]{\@secondoftwo}%
\providecommand \bibfield  [0]{\@secondoftwo}%
\providecommand \translation [1]{[#1]}%
\providecommand \BibitemOpen [0]{}%
\providecommand \bibitemStop [0]{}%
\providecommand \bibitemNoStop [0]{.\EOS\space}%
\providecommand \EOS [0]{\spacefactor3000\relax}%
\providecommand \BibitemShut  [1]{\csname bibitem#1\endcsname}%
\let\auto@bib@innerbib\@empty
\bibitem [{\citenamefont {Shor}(1995)}]{shor1995}%
  \BibitemOpen
  \bibfield  {author} {\bibinfo {author} {\bibfnamefont {P.~W.}\ \bibnamefont
  {Shor}},\ }\bibfield  {title} {\bibinfo {title} {Scheme for reducing
  decoherence in quantum computer memory},\ }\href
  {https://doi.org/10.1103/PhysRevA.52.R2493} {\bibfield  {journal} {\bibinfo
  {journal} {Phys. Rev. A}\ }\textbf {\bibinfo {volume} {52}},\ \bibinfo
  {pages} {R2493} (\bibinfo {year} {1995})}\BibitemShut {NoStop}%
\bibitem [{\citenamefont {Steane}(1996)}]{steane1996}%
  \BibitemOpen
  \bibfield  {author} {\bibinfo {author} {\bibfnamefont {A.~M.}\ \bibnamefont
  {Steane}},\ }\bibfield  {title} {\bibinfo {title} {Error correcting codes in
  quantum theory},\ }\href {https://doi.org/10.1103/PhysRevLett.77.793}
  {\bibfield  {journal} {\bibinfo  {journal} {Phys. Rev. Lett.}\ }\textbf
  {\bibinfo {volume} {77}},\ \bibinfo {pages} {793} (\bibinfo {year}
  {1996})}\BibitemShut {NoStop}%
\bibitem [{\citenamefont {Gottesman}(1997)}]{gottesman1997}%
  \BibitemOpen
  \bibfield  {author} {\bibinfo {author} {\bibfnamefont {D.}~\bibnamefont
  {Gottesman}},\ }\emph {\bibinfo {title} {Stabilizer Codes and Quantum Error
  Correction}},\ \href {https://arxiv.org/abs/quant-ph/9705052} {Ph.D.
  thesis},\ \bibinfo  {school} {California Institute of Technology} (\bibinfo
  {year} {1997}),\ \Eprint {https://arxiv.org/abs/quant-ph/9705052}
  {arXiv:quant-ph/9705052} \BibitemShut {NoStop}%
\bibitem [{\citenamefont {M{\'a}rton}\ and\ \citenamefont
  {Asb{\'o}th}(2025)}]{marton2025optimal}%
  \BibitemOpen
  \bibfield  {author} {\bibinfo {author} {\bibfnamefont {{\'A}.}~\bibnamefont
  {M{\'a}rton}}\ and\ \bibinfo {author} {\bibfnamefont {J.~K.}\ \bibnamefont
  {Asb{\'o}th}},\ }\bibfield  {title} {\bibinfo {title} {Optimal number of
  stabilizer measurement rounds in an idling surface code patch},\ }\href
  {https://doi.org/10.22331/q-2025-06-12-1767} {\bibfield  {journal} {\bibinfo
  {journal} {Quantum}\ }\textbf {\bibinfo {volume} {9}},\ \bibinfo {pages}
  {1767} (\bibinfo {year} {2025})}\BibitemShut {NoStop}%
\bibitem [{\citenamefont {Haug}\ \emph {et~al.}(2026)\citenamefont {Haug},
  \citenamefont {Bharti},\ and\ \citenamefont {Aolita}}]{haug2026timing}%
  \BibitemOpen
  \bibfield  {author} {\bibinfo {author} {\bibfnamefont {T.}~\bibnamefont
  {Haug}}, \bibinfo {author} {\bibfnamefont {K.}~\bibnamefont {Bharti}},\ and\
  \bibinfo {author} {\bibfnamefont {L.}~\bibnamefont {Aolita}},\ }\href
  {https://doi.org/10.48550/arXiv.2608.06242} {\bibinfo {title} {Exponential
  logical-error reduction in quantum memories via optimal syndrome-measurement
  timing}} (\bibinfo {year} {2026}),\ \Eprint
  {https://arxiv.org/abs/2608.06242} {arXiv:2608.06242 [quant-ph]} \BibitemShut
  {NoStop}%
\bibitem [{\citenamefont {Delfosse}\ and\ \citenamefont
  {Reichardt}(2020)}]{delfosse2020short}%
  \BibitemOpen
  \bibfield  {author} {\bibinfo {author} {\bibfnamefont {N.}~\bibnamefont
  {Delfosse}}\ and\ \bibinfo {author} {\bibfnamefont {B.~W.}\ \bibnamefont
  {Reichardt}},\ }\href {https://doi.org/10.48550/arXiv.2008.05051} {\bibinfo
  {title} {Short {Shor}-style syndrome sequences}} (\bibinfo {year} {2020}),\
  \Eprint {https://arxiv.org/abs/2008.05051} {arXiv:2008.05051 [quant-ph]}
  \BibitemShut {NoStop}%
\bibitem [{\citenamefont {Nagayama}\ \emph {et~al.}(2017)\citenamefont
  {Nagayama}, \citenamefont {Fowler}, \citenamefont {Horsman}, \citenamefont
  {Devitt},\ and\ \citenamefont {Van~Meter}}]{nagayama2017defective}%
  \BibitemOpen
  \bibfield  {author} {\bibinfo {author} {\bibfnamefont {S.}~\bibnamefont
  {Nagayama}}, \bibinfo {author} {\bibfnamefont {A.~G.}\ \bibnamefont
  {Fowler}}, \bibinfo {author} {\bibfnamefont {D.}~\bibnamefont {Horsman}},
  \bibinfo {author} {\bibfnamefont {S.~J.}\ \bibnamefont {Devitt}},\ and\
  \bibinfo {author} {\bibfnamefont {R.}~\bibnamefont {Van~Meter}},\ }\bibfield
  {title} {\bibinfo {title} {Surface code error correction on a defective
  lattice},\ }\href {https://doi.org/10.1088/1367-2630/aa5918} {\bibfield
  {journal} {\bibinfo  {journal} {New Journal of Physics}\ }\textbf {\bibinfo
  {volume} {19}},\ \bibinfo {pages} {023050} (\bibinfo {year} {2017})},\
  \Eprint {https://arxiv.org/abs/1607.00627} {arXiv:1607.00627} \BibitemShut
  {NoStop}%
\bibitem [{\citenamefont {Anker}\ and\ \citenamefont
  {Debroy}(2025)}]{anker2025dropout}%
  \BibitemOpen
  \bibfield  {author} {\bibinfo {author} {\bibfnamefont {B.}~\bibnamefont
  {Anker}}\ and\ \bibinfo {author} {\bibfnamefont {D.~M.}\ \bibnamefont
  {Debroy}},\ }\href {https://doi.org/10.48550/arXiv.2512.10871} {\bibinfo
  {title} {Optimized measurement schedules for the surface code with dropout}}
  (\bibinfo {year} {2025}),\ \Eprint {https://arxiv.org/abs/2512.10871}
  {arXiv:2512.10871 [quant-ph]} \BibitemShut {NoStop}%
\bibitem [{\citenamefont {Shah}(2025)}]{shah2025selective}%
  \BibitemOpen
  \bibfield  {author} {\bibinfo {author} {\bibfnamefont {A.}~\bibnamefont
  {Shah}},\ }\emph {\bibinfo {title} {Selective Syndrome Extraction: An
  Optimized Approach to an Expensive Quantum Error Correction Procedure}},\
  \href
  {https://repository.gatech.edu/server/api/core/bitstreams/08577416-6f10-48ba-81af-5021d678ecab/content}
  {\bibinfo {type} {Bachelor's thesis}},\ \bibinfo  {school} {Georgia Institute
  of Technology} (\bibinfo {year} {2025})\BibitemShut {NoStop}%
\bibitem [{\citenamefont {Takagi}\ and\ \citenamefont
  {Fujii}(2020)}]{takagi2020adaptive}%
  \BibitemOpen
  \bibfield  {author} {\bibinfo {author} {\bibfnamefont {S.}~\bibnamefont
  {Takagi}}\ and\ \bibinfo {author} {\bibfnamefont {K.}~\bibnamefont {Fujii}},\
  }\href {https://ipsj.ixsq.nii.ac.jp/records/207289} {\emph {\bibinfo {title}
  {Quantum Error Correction of Repetition Code with Adaptive Syndrome
  Measurement}}},\ \bibinfo {type} {{IPSJ SIG Technical Report}}\ \bibinfo
  {number} {2020-QS-1(3)}\ (\bibinfo  {institution} {Information Processing
  Society of Japan},\ \bibinfo {year} {2020})\BibitemShut {NoStop}%
\bibitem [{\citenamefont {Tansuwannont}\ \emph {et~al.}(2023)\citenamefont
  {Tansuwannont}, \citenamefont {Pato},\ and\ \citenamefont
  {Brown}}]{tansuwannont2023adaptive}%
  \BibitemOpen
  \bibfield  {author} {\bibinfo {author} {\bibfnamefont {T.}~\bibnamefont
  {Tansuwannont}}, \bibinfo {author} {\bibfnamefont {B.}~\bibnamefont {Pato}},\
  and\ \bibinfo {author} {\bibfnamefont {K.~R.}\ \bibnamefont {Brown}},\
  }\bibfield  {title} {\bibinfo {title} {Adaptive syndrome measurements for
  {Shor}-style error correction},\ }\href
  {https://doi.org/10.22331/q-2023-08-08-1075} {\bibfield  {journal} {\bibinfo
  {journal} {Quantum}\ }\textbf {\bibinfo {volume} {7}},\ \bibinfo {pages}
  {1075} (\bibinfo {year} {2023})},\ \Eprint {https://arxiv.org/abs/2208.05601}
  {arXiv:2208.05601} \BibitemShut {NoStop}%
\bibitem [{\citenamefont {Berthusen}\ \emph {et~al.}(2025)\citenamefont
  {Berthusen}, \citenamefont {Tan}, \citenamefont {Huang},\ and\ \citenamefont
  {Gottesman}}]{berthusen2025adaptive}%
  \BibitemOpen
  \bibfield  {author} {\bibinfo {author} {\bibfnamefont {N.}~\bibnamefont
  {Berthusen}}, \bibinfo {author} {\bibfnamefont {S.~J.~S.}\ \bibnamefont
  {Tan}}, \bibinfo {author} {\bibfnamefont {E.}~\bibnamefont {Huang}},\ and\
  \bibinfo {author} {\bibfnamefont {D.}~\bibnamefont {Gottesman}},\ }\bibfield
  {title} {\bibinfo {title} {Adaptive syndrome extraction},\ }\href
  {https://doi.org/10.1103/ps3r-wf84} {\bibfield  {journal} {\bibinfo
  {journal} {PRX Quantum}\ }\textbf {\bibinfo {volume} {6}},\ \bibinfo {pages}
  {030307} (\bibinfo {year} {2025})},\ \Eprint
  {https://arxiv.org/abs/2502.14835} {arXiv:2502.14835} \BibitemShut {NoStop}%
\bibitem [{\citenamefont {Sohn}\ and\ \citenamefont {Oh}(2026)}]{sohn2026skip}%
  \BibitemOpen
  \bibfield  {author} {\bibinfo {author} {\bibfnamefont {V.}~\bibnamefont
  {Sohn}}\ and\ \bibinfo {author} {\bibfnamefont {C.}~\bibnamefont {Oh}},\
  }\href {https://doi.org/10.48550/arXiv.2606.24469} {\bibinfo {title} {When to
  skip syndrome extraction in surface-{GKP} codes}} (\bibinfo {year} {2026}),\
  \Eprint {https://arxiv.org/abs/2606.24469} {arXiv:2606.24469 [quant-ph]}
  \BibitemShut {NoStop}%
\bibitem [{\citenamefont {F{\"o}sel}\ \emph {et~al.}(2018)\citenamefont
  {F{\"o}sel}, \citenamefont {Tighineanu}, \citenamefont {Weiss},\ and\
  \citenamefont {Marquardt}}]{fosel2018}%
  \BibitemOpen
  \bibfield  {author} {\bibinfo {author} {\bibfnamefont {T.}~\bibnamefont
  {F{\"o}sel}}, \bibinfo {author} {\bibfnamefont {P.}~\bibnamefont
  {Tighineanu}}, \bibinfo {author} {\bibfnamefont {T.}~\bibnamefont {Weiss}},\
  and\ \bibinfo {author} {\bibfnamefont {F.}~\bibnamefont {Marquardt}},\
  }\bibfield  {title} {\bibinfo {title} {Reinforcement learning with neural
  networks for quantum feedback},\ }\href
  {https://doi.org/10.1103/PhysRevX.8.031084} {\bibfield  {journal} {\bibinfo
  {journal} {Phys. Rev. X}\ }\textbf {\bibinfo {volume} {8}},\ \bibinfo {pages}
  {031084} (\bibinfo {year} {2018})}\BibitemShut {NoStop}%
\bibitem [{\citenamefont {Nie}\ \emph {et~al.}(2026)\citenamefont {Nie},
  \citenamefont {Zhang},\ and\ \citenamefont {Chen}}]{nie2026feedback}%
  \BibitemOpen
  \bibfield  {author} {\bibinfo {author} {\bibfnamefont {X.}~\bibnamefont
  {Nie}}, \bibinfo {author} {\bibfnamefont {T.}~\bibnamefont {Zhang}},\ and\
  \bibinfo {author} {\bibfnamefont {L.}~\bibnamefont {Chen}},\ }\bibfield
  {title} {\bibinfo {title} {Experiment-compatible measurement-feedback quantum
  state preparation with reinforcement learning},\ }\href
  {https://doi.org/10.1088/0256-307X/43/11/110602} {\bibfield  {journal}
  {\bibinfo  {journal} {Chin. Phys. Lett.}\ }\textbf {\bibinfo {volume} {43}},\
  \bibinfo {pages} {110602} (\bibinfo {year} {2026})}\BibitemShut {NoStop}%
\bibitem [{\citenamefont {Nautrup}\ \emph {et~al.}(2019)\citenamefont
  {Nautrup}, \citenamefont {Delfosse}, \citenamefont {Dunjko}, \citenamefont
  {Briegel},\ and\ \citenamefont {Friis}}]{nautrup2019}%
  \BibitemOpen
  \bibfield  {author} {\bibinfo {author} {\bibfnamefont {H.~P.}\ \bibnamefont
  {Nautrup}}, \bibinfo {author} {\bibfnamefont {N.}~\bibnamefont {Delfosse}},
  \bibinfo {author} {\bibfnamefont {V.}~\bibnamefont {Dunjko}}, \bibinfo
  {author} {\bibfnamefont {H.~J.}\ \bibnamefont {Briegel}},\ and\ \bibinfo
  {author} {\bibfnamefont {N.}~\bibnamefont {Friis}},\ }\bibfield  {title}
  {\bibinfo {title} {Optimizing quantum error correction codes with
  reinforcement learning},\ }\href {https://doi.org/10.22331/q-2019-12-16-215}
  {\bibfield  {journal} {\bibinfo  {journal} {Quantum}\ }\textbf {\bibinfo
  {volume} {3}},\ \bibinfo {pages} {215} (\bibinfo {year} {2019})}\BibitemShut
  {NoStop}%
\bibitem [{\citenamefont {Sweke}\ \emph {et~al.}(2021)\citenamefont {Sweke},
  \citenamefont {Kesselring}, \citenamefont {{van Nieuwenburg}},\ and\
  \citenamefont {Eisert}}]{sweke2021}%
  \BibitemOpen
  \bibfield  {author} {\bibinfo {author} {\bibfnamefont {R.}~\bibnamefont
  {Sweke}}, \bibinfo {author} {\bibfnamefont {M.~S.}\ \bibnamefont
  {Kesselring}}, \bibinfo {author} {\bibfnamefont {E.~P.~L.}\ \bibnamefont
  {{van Nieuwenburg}}},\ and\ \bibinfo {author} {\bibfnamefont
  {J.}~\bibnamefont {Eisert}},\ }\bibfield  {title} {\bibinfo {title}
  {Reinforcement learning decoders for fault-tolerant quantum computation},\
  }\href {https://doi.org/10.1088/2632-2153/abc609} {\bibfield  {journal}
  {\bibinfo  {journal} {Mach. Learn.: Sci. Technol.}\ }\textbf {\bibinfo
  {volume} {2}},\ \bibinfo {pages} {025005} (\bibinfo {year} {2021})},\ \Eprint
  {https://arxiv.org/abs/1810.07207} {arXiv:1810.07207 [quant-ph]} \BibitemShut
  {NoStop}%
\bibitem [{\citenamefont {Wang}\ \emph {et~al.}(2026)\citenamefont {Wang},
  \citenamefont {Nie}, \citenamefont {Dai}, \citenamefont {Ni}, \citenamefont
  {Zhang}, \citenamefont {Zhai},\ and\ \citenamefont
  {Chen}}]{wang2026qubitloss}%
  \BibitemOpen
  \bibfield  {author} {\bibinfo {author} {\bibfnamefont {Y.}~\bibnamefont
  {Wang}}, \bibinfo {author} {\bibfnamefont {X.}~\bibnamefont {Nie}}, \bibinfo
  {author} {\bibfnamefont {J.}~\bibnamefont {Dai}}, \bibinfo {author}
  {\bibfnamefont {Z.}~\bibnamefont {Ni}}, \bibinfo {author} {\bibfnamefont
  {T.}~\bibnamefont {Zhang}}, \bibinfo {author} {\bibfnamefont
  {H.}~\bibnamefont {Zhai}},\ and\ \bibinfo {author} {\bibfnamefont
  {L.}~\bibnamefont {Chen}},\ }\href
  {https://doi.org/10.48550/arXiv.2604.14269} {\bibinfo {title} {{AI}-enabled
  decoding of qubit loss for quantum error-correcting codes}} (\bibinfo {year}
  {2026}),\ \Eprint {https://arxiv.org/abs/2604.14269} {arXiv:2604.14269
  [quant-ph]} \BibitemShut {NoStop}%
\bibitem [{\citenamefont {Liu}\ \emph {et~al.}(2026)\citenamefont {Liu},
  \citenamefont {Ping}, \citenamefont {Zhou}, \citenamefont {Decker},
  \citenamefont {Kalloor}, \citenamefont {Weiden}, \citenamefont {Chen},
  \citenamefont {Shi}, \citenamefont {Javadi-Abhari}, \citenamefont {Iancu},\
  and\ \citenamefont {Li}}]{liu2026alphasyndrome}%
  \BibitemOpen
  \bibfield  {author} {\bibinfo {author} {\bibfnamefont {Y.}~\bibnamefont
  {Liu}}, \bibinfo {author} {\bibfnamefont {S.}~\bibnamefont {Ping}}, \bibinfo
  {author} {\bibfnamefont {J.}~\bibnamefont {Zhou}}, \bibinfo {author}
  {\bibfnamefont {E.}~\bibnamefont {Decker}}, \bibinfo {author} {\bibfnamefont
  {J.}~\bibnamefont {Kalloor}}, \bibinfo {author} {\bibfnamefont
  {M.}~\bibnamefont {Weiden}}, \bibinfo {author} {\bibfnamefont
  {K.}~\bibnamefont {Chen}}, \bibinfo {author} {\bibfnamefont {Y.}~\bibnamefont
  {Shi}}, \bibinfo {author} {\bibfnamefont {A.}~\bibnamefont {Javadi-Abhari}},
  \bibinfo {author} {\bibfnamefont {C.}~\bibnamefont {Iancu}},\ and\ \bibinfo
  {author} {\bibfnamefont {G.}~\bibnamefont {Li}},\ }\bibfield  {title}
  {\bibinfo {title} {{AlphaSyndrome}: Tackling the syndrome measurement circuit
  scheduling problem for {QEC} codes},\ }in\ \href
  {https://doi.org/10.1145/3779212.3790123} {\emph {\bibinfo {booktitle}
  {Proceedings of the 31st ACM International Conference on Architectural
  Support for Programming Languages and Operating Systems, Volume 2}}}\
  (\bibinfo  {publisher} {Association for Computing Machinery},\ \bibinfo
  {year} {2026})\ pp.\ \bibinfo {pages} {77--93},\ \Eprint
  {https://arxiv.org/abs/2601.12509} {arXiv:2601.12509} \BibitemShut {NoStop}%
\bibitem [{\citenamefont {Ye}\ \emph {et~al.}(2026)\citenamefont {Ye},
  \citenamefont {Pabla},\ and\ \citenamefont {Palsberg}}]{ye2026syndrome}%
  \BibitemOpen
  \bibfield  {author} {\bibinfo {author} {\bibfnamefont {J.~Z.}\ \bibnamefont
  {Ye}}, \bibinfo {author} {\bibfnamefont {A.}~\bibnamefont {Pabla}},\ and\
  \bibinfo {author} {\bibfnamefont {J.}~\bibnamefont {Palsberg}},\ }\href
  {https://doi.org/10.48550/arXiv.2609.12020} {\bibinfo {title} {Reinforcement
  learning for syndrome extraction}} (\bibinfo {year} {2026}),\ \Eprint
  {https://arxiv.org/abs/2609.12020} {arXiv:2609.12020 [cs.LG]} \BibitemShut
  {NoStop}%
\bibitem [{\citenamefont {Torlai}\ and\ \citenamefont
  {Melko}(2017)}]{torlai2017}%
  \BibitemOpen
  \bibfield  {author} {\bibinfo {author} {\bibfnamefont {G.}~\bibnamefont
  {Torlai}}\ and\ \bibinfo {author} {\bibfnamefont {R.~G.}\ \bibnamefont
  {Melko}},\ }\bibfield  {title} {\bibinfo {title} {Neural decoder for
  topological codes},\ }\href {https://doi.org/10.1103/PhysRevLett.119.030501}
  {\bibfield  {journal} {\bibinfo  {journal} {Phys. Rev. Lett.}\ }\textbf
  {\bibinfo {volume} {119}},\ \bibinfo {pages} {030501} (\bibinfo {year}
  {2017})}\BibitemShut {NoStop}%
\bibitem [{\citenamefont {Varsamopoulos}\ \emph {et~al.}(2018)\citenamefont
  {Varsamopoulos}, \citenamefont {Criger},\ and\ \citenamefont
  {Bertels}}]{varsamopoulos2018}%
  \BibitemOpen
  \bibfield  {author} {\bibinfo {author} {\bibfnamefont {S.}~\bibnamefont
  {Varsamopoulos}}, \bibinfo {author} {\bibfnamefont {B.}~\bibnamefont
  {Criger}},\ and\ \bibinfo {author} {\bibfnamefont {K.}~\bibnamefont
  {Bertels}},\ }\bibfield  {title} {\bibinfo {title} {Decoding small surface
  codes with feedforward neural networks},\ }\href
  {https://doi.org/10.1088/2058-9565/aa955a} {\bibfield  {journal} {\bibinfo
  {journal} {Quantum Sci. Technol.}\ }\textbf {\bibinfo {volume} {3}},\
  \bibinfo {pages} {015004} (\bibinfo {year} {2018})},\ \Eprint
  {https://arxiv.org/abs/1705.00857} {arXiv:1705.00857 [quant-ph]} \BibitemShut
  {NoStop}%
\bibitem [{\citenamefont {Baireuther}\ \emph {et~al.}(2018)\citenamefont
  {Baireuther}, \citenamefont {O'Brien}, \citenamefont {Tarasinski},\ and\
  \citenamefont {Beenakker}}]{baireuther2018}%
  \BibitemOpen
  \bibfield  {author} {\bibinfo {author} {\bibfnamefont {P.}~\bibnamefont
  {Baireuther}}, \bibinfo {author} {\bibfnamefont {T.~E.}\ \bibnamefont
  {O'Brien}}, \bibinfo {author} {\bibfnamefont {B.}~\bibnamefont
  {Tarasinski}},\ and\ \bibinfo {author} {\bibfnamefont {C.~W.~J.}\
  \bibnamefont {Beenakker}},\ }\bibfield  {title} {\bibinfo {title}
  {Machine-learning-assisted correction of correlated qubit errors in a
  topological code},\ }\href {https://doi.org/10.22331/q-2018-01-29-48}
  {\bibfield  {journal} {\bibinfo  {journal} {Quantum}\ }\textbf {\bibinfo
  {volume} {2}},\ \bibinfo {pages} {48} (\bibinfo {year} {2018})}\BibitemShut
  {NoStop}%
\bibitem [{\citenamefont {Bausch}\ \emph {et~al.}(2024)\citenamefont {Bausch},
  \citenamefont {Senior}, \citenamefont {Heras}, \citenamefont {Edlich},
  \citenamefont {Davies}, \citenamefont {Newman}, \citenamefont {Jones},
  \citenamefont {Satzinger}, \citenamefont {Niu}, \citenamefont {Blackwell},
  \citenamefont {Holland}, \citenamefont {Kafri}, \citenamefont {Atalaya},
  \citenamefont {Gidney}, \citenamefont {Hassabis}, \citenamefont {Boixo},
  \citenamefont {Neven},\ and\ \citenamefont {Kohli}}]{bausch2024}%
  \BibitemOpen
  \bibfield  {author} {\bibinfo {author} {\bibfnamefont {J.}~\bibnamefont
  {Bausch}}, \bibinfo {author} {\bibfnamefont {A.~W.}\ \bibnamefont {Senior}},
  \bibinfo {author} {\bibfnamefont {F.~J.~H.}\ \bibnamefont {Heras}}, \bibinfo
  {author} {\bibfnamefont {T.}~\bibnamefont {Edlich}}, \bibinfo {author}
  {\bibfnamefont {A.}~\bibnamefont {Davies}}, \bibinfo {author} {\bibfnamefont
  {M.}~\bibnamefont {Newman}}, \bibinfo {author} {\bibfnamefont
  {C.}~\bibnamefont {Jones}}, \bibinfo {author} {\bibfnamefont
  {K.}~\bibnamefont {Satzinger}}, \bibinfo {author} {\bibfnamefont {M.~Y.}\
  \bibnamefont {Niu}}, \bibinfo {author} {\bibfnamefont {S.}~\bibnamefont
  {Blackwell}}, \bibinfo {author} {\bibfnamefont {G.}~\bibnamefont {Holland}},
  \bibinfo {author} {\bibfnamefont {D.}~\bibnamefont {Kafri}}, \bibinfo
  {author} {\bibfnamefont {J.}~\bibnamefont {Atalaya}}, \bibinfo {author}
  {\bibfnamefont {C.}~\bibnamefont {Gidney}}, \bibinfo {author} {\bibfnamefont
  {D.}~\bibnamefont {Hassabis}}, \bibinfo {author} {\bibfnamefont
  {S.}~\bibnamefont {Boixo}}, \bibinfo {author} {\bibfnamefont
  {H.}~\bibnamefont {Neven}},\ and\ \bibinfo {author} {\bibfnamefont
  {P.}~\bibnamefont {Kohli}},\ }\bibfield  {title} {\bibinfo {title} {Learning
  high-accuracy error decoding for quantum processors},\ }\href
  {https://doi.org/10.1038/s41586-024-08148-8} {\bibfield  {journal} {\bibinfo
  {journal} {Nature}\ }\textbf {\bibinfo {volume} {635}},\ \bibinfo {pages}
  {834} (\bibinfo {year} {2024})}\BibitemShut {NoStop}%
\bibitem [{\citenamefont {Gidney}(2021)}]{gidney2021stim}%
  \BibitemOpen
  \bibfield  {author} {\bibinfo {author} {\bibfnamefont {C.}~\bibnamefont
  {Gidney}},\ }\bibfield  {title} {\bibinfo {title} {{Stim}: a fast stabilizer
  circuit simulator},\ }\href {https://doi.org/10.22331/q-2021-07-06-497}
  {\bibfield  {journal} {\bibinfo  {journal} {Quantum}\ }\textbf {\bibinfo
  {volume} {5}},\ \bibinfo {pages} {497} (\bibinfo {year} {2021})},\ \Eprint
  {https://arxiv.org/abs/2103.02202} {arXiv:2103.02202} \BibitemShut {NoStop}%
\bibitem [{\citenamefont {Senior}\ \emph {et~al.}(2025)\citenamefont {Senior},
  \citenamefont {Edlich}, \citenamefont {Heras}, \citenamefont {Zhang},
  \citenamefont {Higgott}, \citenamefont {Spencer}, \citenamefont {Applebaum},
  \citenamefont {Blackwell}, \citenamefont {Ledford}, \citenamefont {{\v
  Z}emgulyt{\.e}}, \citenamefont {{\v Z}{\'i}dek}, \citenamefont {Shutty},
  \citenamefont {Cowie}, \citenamefont {Li}, \citenamefont {Holland},
  \citenamefont {Brooks}, \citenamefont {Beattie}, \citenamefont {Newman},
  \citenamefont {Davies}, \citenamefont {Jones}, \citenamefont {Boixo},
  \citenamefont {Neven}, \citenamefont {Kohli},\ and\ \citenamefont
  {Bausch}}]{senior2025alphaqubit2}%
  \BibitemOpen
  \bibfield  {author} {\bibinfo {author} {\bibfnamefont {A.~W.}\ \bibnamefont
  {Senior}}, \bibinfo {author} {\bibfnamefont {T.}~\bibnamefont {Edlich}},
  \bibinfo {author} {\bibfnamefont {F.~J.~H.}\ \bibnamefont {Heras}}, \bibinfo
  {author} {\bibfnamefont {L.~M.}\ \bibnamefont {Zhang}}, \bibinfo {author}
  {\bibfnamefont {O.}~\bibnamefont {Higgott}}, \bibinfo {author} {\bibfnamefont
  {J.~S.}\ \bibnamefont {Spencer}}, \bibinfo {author} {\bibfnamefont
  {T.}~\bibnamefont {Applebaum}}, \bibinfo {author} {\bibfnamefont
  {S.}~\bibnamefont {Blackwell}}, \bibinfo {author} {\bibfnamefont
  {J.}~\bibnamefont {Ledford}}, \bibinfo {author} {\bibfnamefont
  {A.}~\bibnamefont {{\v Z}emgulyt{\.e}}}, \bibinfo {author} {\bibfnamefont
  {A.}~\bibnamefont {{\v Z}{\'i}dek}}, \bibinfo {author} {\bibfnamefont
  {N.}~\bibnamefont {Shutty}}, \bibinfo {author} {\bibfnamefont
  {A.}~\bibnamefont {Cowie}}, \bibinfo {author} {\bibfnamefont
  {Y.}~\bibnamefont {Li}}, \bibinfo {author} {\bibfnamefont {G.}~\bibnamefont
  {Holland}}, \bibinfo {author} {\bibfnamefont {P.}~\bibnamefont {Brooks}},
  \bibinfo {author} {\bibfnamefont {C.}~\bibnamefont {Beattie}}, \bibinfo
  {author} {\bibfnamefont {M.}~\bibnamefont {Newman}}, \bibinfo {author}
  {\bibfnamefont {A.}~\bibnamefont {Davies}}, \bibinfo {author} {\bibfnamefont
  {C.}~\bibnamefont {Jones}}, \bibinfo {author} {\bibfnamefont
  {S.}~\bibnamefont {Boixo}}, \bibinfo {author} {\bibfnamefont
  {H.}~\bibnamefont {Neven}}, \bibinfo {author} {\bibfnamefont
  {P.}~\bibnamefont {Kohli}},\ and\ \bibinfo {author} {\bibfnamefont
  {J.}~\bibnamefont {Bausch}},\ }\href
  {https://doi.org/10.48550/arXiv.2512.07737} {\bibinfo {title} {A scalable and
  real-time neural decoder for topological quantum codes}} (\bibinfo {year}
  {2025}),\ \Eprint {https://arxiv.org/abs/2512.07737} {arXiv:2512.07737
  [quant-ph]} \BibitemShut {NoStop}%
\bibitem [{\citenamefont {Panteleev}\ and\ \citenamefont
  {Kalachev}(2021)}]{panteleev2021degenerate}%
  \BibitemOpen
  \bibfield  {author} {\bibinfo {author} {\bibfnamefont {P.}~\bibnamefont
  {Panteleev}}\ and\ \bibinfo {author} {\bibfnamefont {G.}~\bibnamefont
  {Kalachev}},\ }\bibfield  {title} {\bibinfo {title} {Degenerate quantum
  {LDPC} codes with good finite length performance},\ }\href
  {https://doi.org/10.22331/q-2021-11-22-585} {\bibfield  {journal} {\bibinfo
  {journal} {Quantum}\ }\textbf {\bibinfo {volume} {5}},\ \bibinfo {pages}
  {585} (\bibinfo {year} {2021})},\ \Eprint {https://arxiv.org/abs/1904.02703}
  {arXiv:1904.02703} \BibitemShut {NoStop}%
\bibitem [{\citenamefont {Higgott}\ and\ \citenamefont
  {Gidney}(2025)}]{higgott2025sparse}%
  \BibitemOpen
  \bibfield  {author} {\bibinfo {author} {\bibfnamefont {O.}~\bibnamefont
  {Higgott}}\ and\ \bibinfo {author} {\bibfnamefont {C.}~\bibnamefont
  {Gidney}},\ }\bibfield  {title} {\bibinfo {title} {Sparse blossom: correcting
  a million errors per core second with minimum-weight matching},\ }\href
  {https://doi.org/10.22331/q-2025-01-20-1600} {\bibfield  {journal} {\bibinfo
  {journal} {Quantum}\ }\textbf {\bibinfo {volume} {9}},\ \bibinfo {pages}
  {1600} (\bibinfo {year} {2025})},\ \Eprint {https://arxiv.org/abs/2303.15933}
  {arXiv:2303.15933} \BibitemShut {NoStop}%
\bibitem [{\citenamefont {Sivak}\ \emph {et~al.}(2026)\citenamefont {Sivak},
  \citenamefont {Morvan}, \citenamefont {Broughton}, \citenamefont
  {Corti{\~n}as}, \citenamefont {Bausch} \emph {et~al.}}]{sivak2026control}%
  \BibitemOpen
  \bibfield  {author} {\bibinfo {author} {\bibfnamefont {V.}~\bibnamefont
  {Sivak}}, \bibinfo {author} {\bibfnamefont {A.}~\bibnamefont {Morvan}},
  \bibinfo {author} {\bibfnamefont {M.}~\bibnamefont {Broughton}}, \bibinfo
  {author} {\bibfnamefont {R.~G.}\ \bibnamefont {Corti{\~n}as}}, \bibinfo
  {author} {\bibfnamefont {J.}~\bibnamefont {Bausch}}, \emph {et~al.},\
  }\bibfield  {title} {\bibinfo {title} {Reinforcement learning control of
  quantum error correction},\ }\href
  {https://doi.org/10.1038/s41586-026-10759-2} {\bibfield  {journal} {\bibinfo
  {journal} {Nature}\ }\textbf {\bibinfo {volume} {655}},\ \bibinfo {pages}
  {879} (\bibinfo {year} {2026})}\BibitemShut {NoStop}%
\bibitem [{\citenamefont {Gong}\ and\ \citenamefont
  {Hu}(2026)}]{gong2026selfcalibrating}%
  \BibitemOpen
  \bibfield  {author} {\bibinfo {author} {\bibfnamefont {W.}~\bibnamefont
  {Gong}}\ and\ \bibinfo {author} {\bibfnamefont {H.-Y.}\ \bibnamefont {Hu}},\
  }\href {https://doi.org/10.48550/arXiv.2608.05686} {\bibinfo {title}
  {Provably efficient self-calibrating quantum fault tolerance}} (\bibinfo
  {year} {2026}),\ \Eprint {https://arxiv.org/abs/2608.05686} {arXiv:2608.05686
  [quant-ph]} \BibitemShut {NoStop}%
\bibitem [{\citenamefont {Bhardwaj}\ \emph {et~al.}(2026)\citenamefont
  {Bhardwaj}, \citenamefont {Takou}, \citenamefont {Lin},\ and\ \citenamefont
  {Brown}}]{bhardwaj2025drifting}%
  \BibitemOpen
  \bibfield  {author} {\bibinfo {author} {\bibfnamefont {D.}~\bibnamefont
  {Bhardwaj}}, \bibinfo {author} {\bibfnamefont {E.}~\bibnamefont {Takou}},
  \bibinfo {author} {\bibfnamefont {Y.}~\bibnamefont {Lin}},\ and\ \bibinfo
  {author} {\bibfnamefont {K.~R.}\ \bibnamefont {Brown}},\ }\bibfield  {title}
  {\bibinfo {title} {Adaptive estimation of drifting noise in quantum error
  correction},\ }\href {https://doi.org/10.1103/z1hc-nqw5} {\bibfield
  {journal} {\bibinfo  {journal} {PRX Quantum}\ }\textbf {\bibinfo {volume}
  {7}},\ \bibinfo {pages} {033024} (\bibinfo {year} {2026})},\ \Eprint
  {https://arxiv.org/abs/2511.09491} {arXiv:2511.09491 [quant-ph]} \BibitemShut
  {NoStop}%
\bibitem [{\citenamefont {Vaswani}\ \emph {et~al.}(2017)\citenamefont
  {Vaswani}, \citenamefont {Shazeer}, \citenamefont {Parmar}, \citenamefont
  {Uszkoreit}, \citenamefont {Jones}, \citenamefont {Gomez}, \citenamefont
  {Kaiser},\ and\ \citenamefont {Polosukhin}}]{vaswani2017}%
  \BibitemOpen
  \bibfield  {author} {\bibinfo {author} {\bibfnamefont {A.}~\bibnamefont
  {Vaswani}}, \bibinfo {author} {\bibfnamefont {N.}~\bibnamefont {Shazeer}},
  \bibinfo {author} {\bibfnamefont {N.}~\bibnamefont {Parmar}}, \bibinfo
  {author} {\bibfnamefont {J.}~\bibnamefont {Uszkoreit}}, \bibinfo {author}
  {\bibfnamefont {L.}~\bibnamefont {Jones}}, \bibinfo {author} {\bibfnamefont
  {A.~N.}\ \bibnamefont {Gomez}}, \bibinfo {author} {\bibfnamefont
  {{\L}.}~\bibnamefont {Kaiser}},\ and\ \bibinfo {author} {\bibfnamefont
  {I.}~\bibnamefont {Polosukhin}},\ }\bibfield  {title} {\bibinfo {title}
  {Attention is all you need},\ }in\ \href
  {https://proceedings.neurips.cc/paper/2017/hash/3f5ee243547dee91fbd053c1c4a845aa-Abstract.html}
  {\emph {\bibinfo {booktitle} {Advances in Neural Information Processing
  Systems}}},\ Vol.~\bibinfo {volume} {30}\ (\bibinfo {year}
  {2017})\BibitemShut {NoStop}%
\bibitem [{\citenamefont {Su}\ \emph {et~al.}(2024)\citenamefont {Su},
  \citenamefont {Ahmed}, \citenamefont {Lu}, \citenamefont {Pan}, \citenamefont
  {Bo},\ and\ \citenamefont {Liu}}]{su2024}%
  \BibitemOpen
  \bibfield  {author} {\bibinfo {author} {\bibfnamefont {J.}~\bibnamefont
  {Su}}, \bibinfo {author} {\bibfnamefont {M.}~\bibnamefont {Ahmed}}, \bibinfo
  {author} {\bibfnamefont {Y.}~\bibnamefont {Lu}}, \bibinfo {author}
  {\bibfnamefont {S.}~\bibnamefont {Pan}}, \bibinfo {author} {\bibfnamefont
  {W.}~\bibnamefont {Bo}},\ and\ \bibinfo {author} {\bibfnamefont
  {Y.}~\bibnamefont {Liu}},\ }\bibfield  {title} {\bibinfo {title} {{RoFormer}:
  Enhanced transformer with rotary position embedding},\ }\href
  {https://doi.org/10.1016/j.neucom.2023.127063} {\bibfield  {journal}
  {\bibinfo  {journal} {Neurocomputing}\ }\textbf {\bibinfo {volume} {568}},\
  \bibinfo {pages} {127063} (\bibinfo {year} {2024})}\BibitemShut {NoStop}%
\bibitem [{\citenamefont {Williams}(1992)}]{williams1992}%
  \BibitemOpen
  \bibfield  {author} {\bibinfo {author} {\bibfnamefont {R.~J.}\ \bibnamefont
  {Williams}},\ }\bibfield  {title} {\bibinfo {title} {Simple statistical
  gradient-following algorithms for connectionist reinforcement learning},\
  }\href {https://doi.org/10.1007/BF00992696} {\bibfield  {journal} {\bibinfo
  {journal} {Mach. Learn.}\ }\textbf {\bibinfo {volume} {8}},\ \bibinfo {pages}
  {229} (\bibinfo {year} {1992})}\BibitemShut {NoStop}%
\bibitem [{\citenamefont {Sutton}\ and\ \citenamefont
  {Barto}(2018)}]{sutton2018}%
  \BibitemOpen
  \bibfield  {author} {\bibinfo {author} {\bibfnamefont {R.~S.}\ \bibnamefont
  {Sutton}}\ and\ \bibinfo {author} {\bibfnamefont {A.~G.}\ \bibnamefont
  {Barto}},\ }\href
  {https://mitpress.mit.edu/9780262039246/reinforcement-learning/} {\emph
  {\bibinfo {title} {Reinforcement Learning: An Introduction}}},\ \bibinfo
  {edition} {2nd}\ ed.\ (\bibinfo  {publisher} {MIT Press},\ \bibinfo {year}
  {2018})\BibitemShut {NoStop}%
\bibitem [{\citenamefont {Lin}\ \emph {et~al.}(2017)\citenamefont {Lin},
  \citenamefont {Goyal}, \citenamefont {Girshick}, \citenamefont {He},\ and\
  \citenamefont {Doll{\'a}r}}]{lin2017}%
  \BibitemOpen
  \bibfield  {author} {\bibinfo {author} {\bibfnamefont {T.-Y.}\ \bibnamefont
  {Lin}}, \bibinfo {author} {\bibfnamefont {P.}~\bibnamefont {Goyal}}, \bibinfo
  {author} {\bibfnamefont {R.}~\bibnamefont {Girshick}}, \bibinfo {author}
  {\bibfnamefont {K.}~\bibnamefont {He}},\ and\ \bibinfo {author}
  {\bibfnamefont {P.}~\bibnamefont {Doll{\'a}r}},\ }\bibfield  {title}
  {\bibinfo {title} {Focal loss for dense object detection},\ }in\ \href
  {https://doi.org/10.1109/ICCV.2017.324} {\emph {\bibinfo {booktitle}
  {Proceedings of the IEEE International Conference on Computer Vision}}}\
  (\bibinfo {year} {2017})\BibitemShut {NoStop}%
\bibitem [{\citenamefont {Loshchilov}\ and\ \citenamefont
  {Hutter}(2019)}]{loshchilov2019}%
  \BibitemOpen
  \bibfield  {author} {\bibinfo {author} {\bibfnamefont {I.}~\bibnamefont
  {Loshchilov}}\ and\ \bibinfo {author} {\bibfnamefont {F.}~\bibnamefont
  {Hutter}},\ }\bibfield  {title} {\bibinfo {title} {Decoupled weight decay
  regularization},\ }in\ \href {https://arxiv.org/abs/1711.05101} {\emph
  {\bibinfo {booktitle} {International Conference on Learning
  Representations}}}\ (\bibinfo {year} {2019})\ \Eprint
  {https://arxiv.org/abs/1711.05101} {arXiv:1711.05101 [cs.LG]} \BibitemShut
  {NoStop}%
\end{thebibliography}%
